\documentclass[a4paper,11pt]{article}
\usepackage{graphicx,amssymb,amstext,amsmath,mathabx,mathtools,esvect,utfsym}
\usepackage[normalem]{ulem}

\usepackage{floatflt}
\usepackage{subcaption}
\usepackage[dvipsnames]{xcolor}

\definecolor{cbl}{rgb}{0,0,1}                

\newcommand{\bc}{\begin{center}}
\newcommand{\ec}{\end{center}}
\def\ba#1{\begin{array}{#1}\displaystyle}
\newcommand{\ea}{\end{array}}

\newcommand{\beq}{\begin{equation}}
\newcommand{\eeq}{\end{equation}}
\newcommand{\beqa}{\begin{eqnarray}}
\newcommand{\eeqa}{\end{eqnarray}}

\newcommand{\bi}{\begin{itemize}}
\newcommand{\ei}{\end{itemize}}
\newcommand{\rbr}[1]{\left(#1\right)}
\newcommand{\sbr}[1]{\left[#1\right]}
\newcommand{\cbr}[1]{\left\{#1\right\}}
\newcommand{\abs}[1]{\left\vert#1\right\vert}

\newcommand{\p}{\partial}

\newcommand{\bra}{\langle}
\newcommand{\ket}{\rangle}

\newcommand{\ri}{{\rm i}}

\newcommand{\varep}{\varepsilon}

\newcommand{\TTb}{{\mathrm{T} \bar{\mathrm{T}}}}

\def\ta{\theta}

\usepackage{cite}

\definecolor{purple_nice}{rgb}{0.4,0.2,0.7}
\definecolor{fuel_blue}{RGB}{42,162,185}
\definecolor{YInMn_blue}{RGB}{46, 80, 144}
\definecolor{ultramarine}{RGB}{63, 0, 255}
\definecolor{KLEIN_blue}{rgb}{0, 0.18, 0.65}
\usepackage[linktocpage=true]{hyperref}
\hypersetup{
    colorlinks=true,
    linkcolor=YInMn_blue,
    citecolor=ultramarine,
    filecolor=fuel_blue,
    urlcolor=KLEIN_blue,
}

\begin{document}

\begin{titlepage}
\title{Exploring Exotic UV Completions via $\TTb$ Perturbations}
\author{Fabio Sailis{\color{blue} {$^{\diamondsuit, \spadesuit,\usym{1F319}}$}}, Olalla A. Castro-Alvaredo{\color{red} {$^\heartsuit$}} and Stefano Negro{\color{green} {$^\clubsuit$}}}
\date{\small {\color{blue} {$^\diamondsuit$}}  Wilczek Quantum Center, Shanghai Institute for Advanced Studies,\\ University of Science and Technology, Shanghai 201315, China\\
\medskip
{\color{blue} {$^\spadesuit$}} Shanghai Research Center for Quantum Sciences, Shanghai 201315, China\\
\medskip
{\color{blue} {$\usym{1F319}$}} Hefei National Laboratory, Hefei 230088, China\\
\medskip
{\color{red} {$^\heartsuit$}}  Department of Mathematics, City St George's, University of London,\\ 10 Northampton Square EC1V 0HB, UK\\
\medskip
{\color{green} {$^\clubsuit$}}  Department of Mathematics, University of York,
Heslington, York YO10 5DD, UK\\
\medskip
}
\maketitle
\begin{abstract}
The special properties of UV-complete, integrable quantum field theories perturbed by irrelevant operators such as $\TTb$ have been known for some time. A salient feature of these theories is the non-standard large-temperature behaviour of the ground-state energy, which develops a square-root branching point. This is known as a Hagedorn singularity. In this paper we provide new analytical and numerical evidence, that a large family of integrable quantum field theories known as $N$CDD models, have a Hagedorn singularity which is robust under parameter changes. Second, we show something remarkable, namely that starting with an integrable quantum field theory which presents a Hagedorn singularity and perturbing it by $\TTb$ can restore UV-completion, while retaining a non-standard large temperature behaviour of the ground-state energy. This ``exotic'' scaling is characterized by a ground-state energy that no longer has a branching point at a finite temperature $T_c$ and scales at large temperatures as a third root of temperature, rather than linearly. We support our findings with numerical results for a single-particle theory whose scattering matrix consists of two hyperbolic blocks. Our work suggests that by constructing scattering matrices with increasing numbers of hyperbolic blocks, it is possible to construct a family of UV-complete integrable quantum field theories with a range of new ground-state energy scalings. These are scalings that are ``slower''  than both the Hagedorn and the standard conformal scaling at high energies, meaning that they involve a leading power $\frac{1}{2\ell+1}$ of temperature with $\ell\in \mathbb{Z}^+$.
\end{abstract}

\bigskip
\bigskip
\noindent {\bfseries Keywords:} Integrable Quantum Field Theory, Thermodynamic Bethe Ansatz, Irrelevant Perturbations, Hagedorn Singularity

\vfill

\noindent 
{{\color{blue} {$^{\usym{1F319}}$}}}fabiosailis@hfnl.cn \\
{{\color{red} {$^\heartsuit$}}}o.castro-alvaredo@city.ac.uk\\
{{\color{green} {$^\clubsuit$}}}stefano.negro@york.ac.uk

\hfill \today
\end{titlepage}
\section{Introduction}

Integrable quantum field theories (IQFTs) in 1+1 dimensions play a significant role in our global understanding of quantum field theory. Their most notable property is solvability. It is possible, at least a priori, to compute all correlation functions of local fields exactly. The fact that this is possible at all is due to the interplay of low space-time dimensionality and the existence of an infinite number of independent conserved quantities \cite{Zamolodchikov:1978xm, mussardobook,smatrixbook}. 

Exact solvability manifests itself in various ways. In the present work, two results play a central role. First, the thermodynamic properties of the theory at thermal equilibrium can be fully characterized via the thermodynamic Bethe ansatz (TBA) approach \cite{Zamolodchikov:1989cf,tba2}. Second, the scattering amplitudes of all allowed scattering processes, i.e. the $S$-matrices, can be computed exactly via the $S$-matrix bootstrap program and factorized into scattering amplitudes of two-body processes \cite{Zamolodchikov:1978xm,Zamolodchikov:1977yy,Parke:1980ki}. These two results are connected, since the two-body $S$-matrices are the main input required to solve the TBA equations.  

Exact solvability and the powerful mathematical structures that accompany it, make IQFTs uniquely amenable to detailed study and classification. In particular, a fundamental question is whether one could classify all integrable $S$-matrices and, in doing so, determine the high-energy properties of the associated IQFTs. These high-energy/temperature properties are important because they reveal the UV features of the theory. In particular, they can be used to determine whether or not the theory is UV-complete. A definition of UV-completeness can be given from several different viewpoints. From a thermodynamic perspective a ``standard'' UV complete theory is such that its free energy density at thermal equilibrium scales quadratically with the temperature at high temperatures \cite{ceff1,ceff2}
\begin{equation}
    f(T) \underset{T\to\infty}{\sim} - \frac{\pi}{6} c_{\rm eff} T^2\;,
\label{eq:UV_complete_free_energy_density}
\end{equation}
where $c_{\rm eff}$ is the effective central charge of the UV conformal field theory. Assuming relativistic invariance, we can swap the roles of space and time and assume a zero-temperature QFT perspective, reinterpreting the free energy density in terms of the ground-state energy $E(R) = R f(1/R)$ on a circle of circumference $R=1/T$ \cite{Zamolodchikov:1989cf}. We then see that the scaling \eqref{eq:UV_complete_free_energy_density} 
is characterized universally by a \emph{Casimir behaviour}
\begin{equation}
    E(R) \underset{R\to0^+}{\sim} -\frac{\pi}{6R} c_{\rm eff}\;.
\label{eq:intro_casimir}
\end{equation}
%

An alternative way of thinking about the construction of IQFTs is to approach them from the viewpoint of irrelevant perturbations. It has been known for many years now that irrelevant perturbations of IQFTs by the operator $\TTb$ and its higher spin generalizations modify the $S$-matrix and the UV properties of the theory while retaining integrability \cite{Zamolodchikov:2004ce,Smirnov:2016lqw,Cavaglia:2016oda,Doyon2022,Doyon_2024,Doyon:2026DHY}. The $S$-matrix is modified by a simple phase factor which changes its asymptotic properties, introduces a new length scale, and, for the appropriate sign of the deformation parameter, leads to a loss of the standard UV asymptotics \eqref{eq:intro_casimir} in favour of what is known as \emph{Hagedorn behaviour}. Concretely, in these theories the ground-state energy develops a square-root branching point at a finite radius $R_{\rm c}>0$, corresponding to a finite temperature $T_{\rm c} = 1/R_{\rm c} < \infty$:
\begin{equation}
    E(R) \underset{R\sim R_{\rm c}}{\sim} E_{\rm c} + A \sqrt{R - R_{\rm c}}\;,
\label{eq:intro_Hagedorn}
\end{equation}
where $E_{\rm c}$ and $A$ are constants. The free energy then reads
\begin{equation}
    f(T) \underset{T\sim T_{\rm c}}{\sim} E_{\rm c} T_{\rm c} + A \sqrt{T_{\rm c} - T}\;.
\end{equation}
The resulting IQFTs provide paradigmatic examples of {\it asymptotic fragility} \cite{Dubovsky:2012wk,Dubovsky_2013,Dubovsky:2017cnj} (as opposed to asymptotic safety): their scattering amplitudes remain well defined at arbitrarily high energy scales, but they do not admit a conventional local UV fixed point. In these theories, the exponential  growth of the density of states implied by the Hagedorn behaviour \eqref{eq:intro_Hagedorn} obstructs canonical thermodynamics above the finite temperature {{$T_{\rm c}$}} while a description in terms of local observables remains elusive. The apparent non-local nature of these theories can be understood in several complementary ways. One viewpoint is to interpret the new length scale introduced by the perturbation as a new fundamental length, such that the short-distance degrees of freedom are no longer point-like but extended \cite{Dubovsky:2012wk,Cardy:2020olv}.
A complementary picture comes from algebraic quantum field theory. Algebraic constructions with {{generalised $\TTb$}} scattering phases yield {\it wedge-local} fields and the existence of non-trivial observables localised in bounded spacetime remains an open question \cite{GrosseGandalf_2007,Lechner_2011}. Further evidence arises from the form-factor bootstrap program \cite{KW,smirnov1992book}. {{Here}} locality imposes strong constraints on the form factors of observables \cite{Bostelmann:2014zda} which appear to be violated by this class of models \cite{Sailis_2025}. These results provide qualitative support for the lack of locality, at least in its strict sense, although they do not establish {in general the} absence of local observables. A distinction between physical and explicitly non-local observables has also been investigated in $\TTb$-deformed CFTs \cite{Cardy:2018sdv,Cardy:2019qao,Chen:2025jzb,He:2025TTbarReview}. 
Yet a different combination of UV properties is realized by the $N$CDD models introduced in \cite{Camilo:2021gro}. These are single-particle IQFTs whose scattering matrices consist of finite products of CDD factors (of sinh-Gordon/hyperbolic type). They exhibit Hagedorn behaviour, even though the corresponding scattering functions allow for a rigorous construction of local observable algebras \cite{BOSTELMANN_2011}.
Similar properties are found for the bosonic version of the sinh-Gordon model studied in \cite{Mussardo:1999aj} and the more recent non-diagonal $S$-matrices proposed in \cite{Ahn:2024scc}.

In this work we refine the analytical and numerical understanding of the $N$CDD models, building on the results of \cite{Camilo:2021gro}. We then extend this framework by constructing a further class of theories through a critically tuned $\TTb$-deformation. We show both analytically and numerically how this deformation removes the Hagedorn singularity and produces a thermodynamic UV completion which is nonetheless distinct from the standard conformal scaling \eqref{eq:UV_complete_free_energy_density} of the ground-state energy at high temperatures. More precisely, we construct new integrable theories that are UV-complete in the sense that their thermodynamic free energy is a smooth function at all energy scales, but where the {{high-temperature}} scaling is nonetheless ``exotic'', namely not linear but a power of temperature smaller than 2. Hence, these critically deformed $N$CDD models broaden the range of UV behaviours beyond the familiar examples of conventional asymptotically safe/CFT and fragile scenarios. 

\medskip 
{{The remainder of this work}} is organized as follows: in Section \ref{Section2} we introduce the $N$-dependent family of $N$CDD models, with $N\in\mathbb{N}$, and discuss their $S$-matrices. Employing TBA techniques, we show that {{for $N>1$}} the ground-state energy has a square-root branching point at a critical value of the temperature and that this branching point is robust under smooth changes to the $S$-matrix parameters. {{In Section \ref{sec:2CDD_model} we look more closely at a specific representative of the $N$CDD family of models with $N=2$ which will be the main subject of our numerical explorations.}}
In Section \ref{Section3} we {recall} the effect of a $\TTb$ perturbation on the $S$-matrix and the ground-state energy for standard IQFTs possessing a UV fixed point described by CFT.  In Section \ref{Section4} we show how a fine-tuned $\TTb$ perturbation of an $N$CDD model is capable of removing the branching point of the ground-state energy, turning the latter into a smooth function of the temperature that scales asymptotically with a non-trivial power law. While the general resulting exponent is $1/3$, a further fine-tuning of the $S$-matrix parameters can, in principle, reduce it further to $1/(2n+1)$ with $n>1$. We conclude in Section \ref{Conclusion}. There are two appendices. In Appendix A we describe the numerical algorithm that we used to solve the TBA equations in the presence of the branching point, known as pseudo-arc-length continuation (PALC). In Appendix B we discuss the application of this algorithm to the $2$CDD model.

\section{The \texorpdfstring{$N$}{N}CDD models}
\label{Section2}

In this section we review the $N$CDD models introduced in \cite{Camilo:2021gro}.

Consider a factorised scattering theory containing a single particle species. The particle is stable, massive and self-conjugate, and has mass $M$. Its two-body scattering amplitude $S\rbr{\theta}$ depends on the rapidity difference $\theta=\vartheta_1-\vartheta_2$, where the individual rapidities parametrise the relativistic dispersion relation
\begin{equation}
    e^2 - p^2 = M^2\quad \Longrightarrow \quad p = M \sinh\vartheta\;,\quad e = M \cosh\vartheta\;.
\label{eq:relat_dispersion_relation}
\end{equation}
In order to define a consistent scattering theory, $S\rbr{\theta}$ has to obey a number of conditions \cite{Bombardelli:2016scq}. In the case of a single stable particle species, there is no internal degeneracy and the scattering amplitude $S\rbr{\theta}$ is a function with trivial matrix structure, meaning that the \emph{Yang-Baxter equation} is automatically obeyed.
The remaining conditions that the two-body amplitude must satisfy are the elastic unitarity and crossing symmetry
\begin{equation}
    S\rbr{\theta} S\rbr{-\theta} = 1\;,\qquad S\rbr{\theta} = S\rbr{\ri\pi - \theta}\;,
\label{eq:unitarity_crossing}
\end{equation}
together with \emph{real analyticity},
\begin{equation}
    S\rbr{\theta}^{\ast}=S\rbr{-\theta^{\ast}}\;.
\label{eq:real_analyticity}
\end{equation}
These relations imply the \emph{physical unitarity condition} $\abs{S\rbr{\theta}}=1\,,\,\forall \theta\in\mathbb{R}$. Scalar multiplicative factors satisfying the unitarity and crossing equations are called \emph{CDD factors} \cite{Castillejo:1955ed}. They represent an ambiguity in the scattering amplitude. In general, their admissibility also depends on real analyticity, the prescribed spectrum and, when applicable, the bound-state bootstrap.

\begin{figure}[ht]
    \centering
    \includegraphics[width=.7\linewidth]{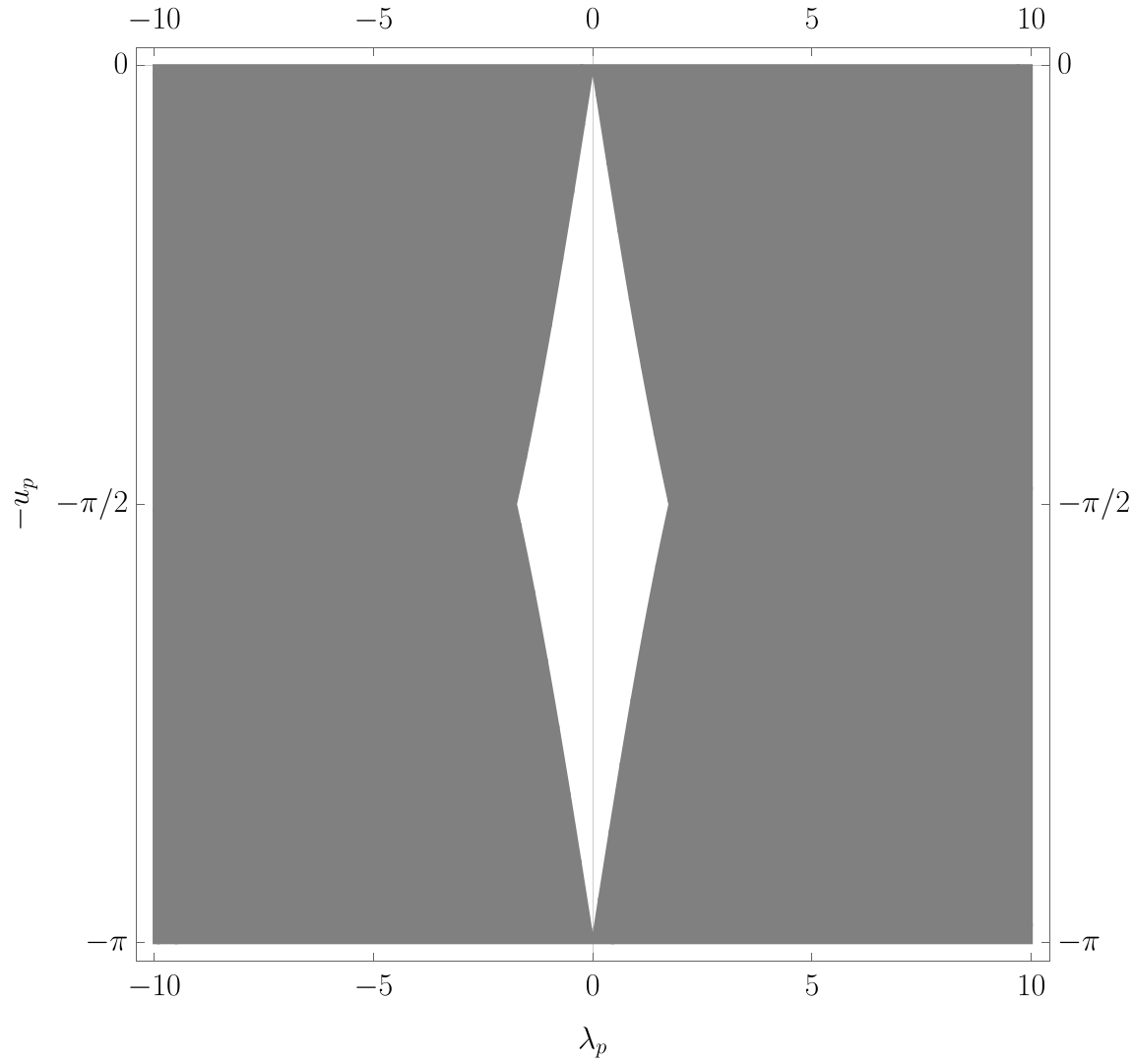}
    \caption{The grey-shaded area is the region in which the interpretation of a pole in terms of a metastable particle is justified. Note that this is {a necessary but not sufficient} condition. Additional conditions may need to be checked.}
    \label{fig:metastable_region_of_validity}
\end{figure}

The rapidity parametrisation resolves the two-particle threshold cuts of the Mandelstam variable
\begin{equation}
    s\rbr{\theta}=2M^2\rbr{1+\cosh\theta}=4M^2\cosh^2\rbr{\theta/2}\;,
\label{eq:mandelstam_rapidity}
\end{equation}
which maps the physical $s$-variable sheet to the \emph{physical strip} is $0<{\rm Im}\,\theta<\pi$. In the purely elastic setting considered here, the usual analyticity assumption is that $S\rbr{\theta}$ is meromorphic in the rapidity plane, which excludes the existence of multi-particle thresholds other than the two-particle ones. A necessary pole-location requirement associated with \emph{macro-causality} then excludes off-axis poles in the physicsl strip. Moreover, \eqref{eq:unitarity_crossing} implies
\begin{equation}
    S\rbr{\theta+\ri\pi}=S\rbr{\theta}^{-1}\;,\qquad S\rbr{\theta+2\ri\pi}=S\rbr{\theta}\;.
\label{eq:S_matrix_periodicity}
\end{equation}
Thus, modulo $2\pi\ri$, an admissible pole must either lie on the imaginary axis or in the lower, unphysical strip $-\pi<{\rm Im}\,\theta<0$. Physical unitarity and crossing exclude poles on the real $\theta$-line and on the lines ${\rm Im}\theta = \pm \pi$.
\begin{figure}
    \centering
    \includegraphics[width=\linewidth]{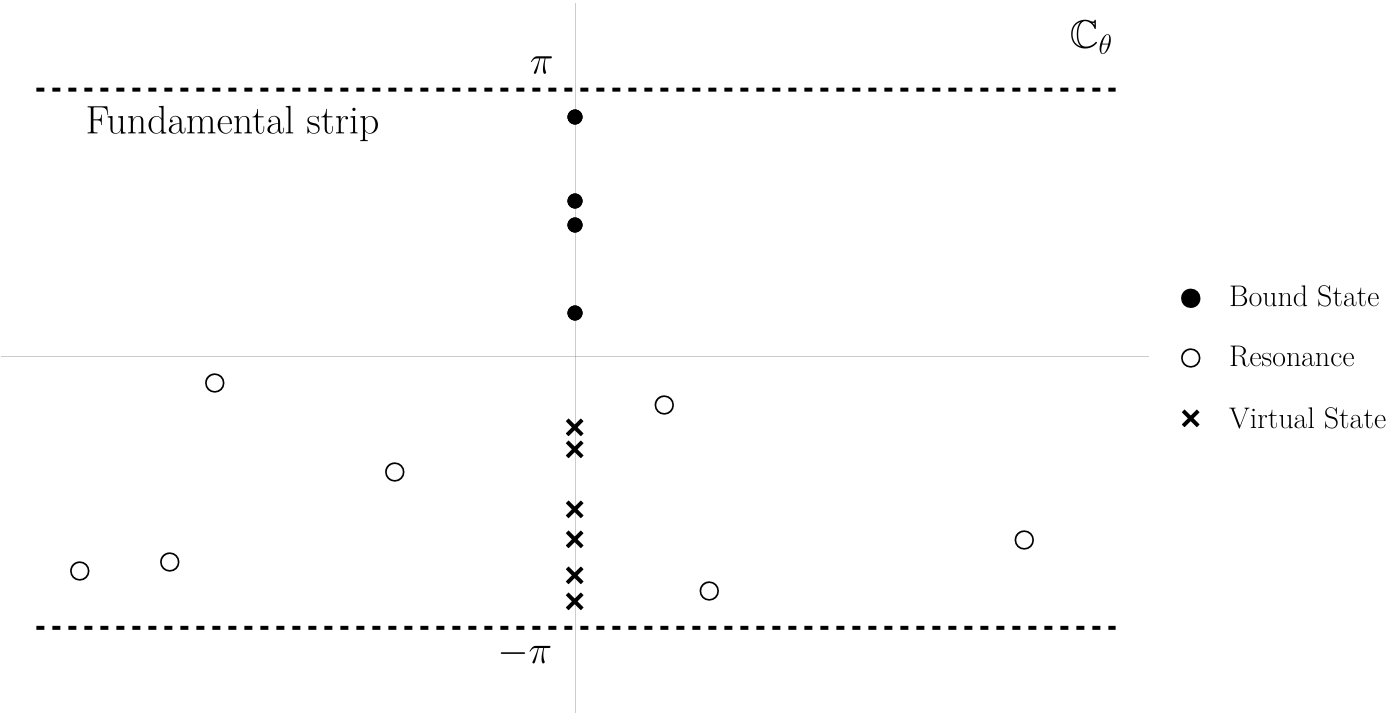}
    \caption{$S$-matrix poles on the fundamental strip ${\rm Im}\,\theta\in \rbr{-\pi,\pi}$ of the complex $\theta$-plane and their physical interpretation.}
    \label{fig:S_matrix_poles}
\end{figure}
The interpretation of a pole depends on its sheet, channel and residue, as well as its position; see \cite{smatrixbook,perelomov1998quantum,newton2013scattering}. For isolated poles, the standard possibilities are as follows (see Figure \ref{fig:S_matrix_poles}).
\begin{itemize}
    \item $\theta_p=\ri u_p$, with $0<u_p<\pi$. A simple \emph{direct-channel} bound-state pole has mass
    \begin{equation}
        M_p=2M\cos\rbr{u_p/2}\;,
        \qquad S\rbr{\theta}\underset{\theta\to\ri u_p}{\sim}
        \frac{\ri g_p^2}{\theta-\ri u_p}\;,
        \qquad g_p^2>0\;,
    \end{equation}
    where the residue condition assumes a unitary theory and the standard scattering convention. Crossing symmetry requires a pole at $\ri\rbr{\pi-u_p}$ with the opposite residue, representing the same particle in the crossed channel. Coincident direct and crossed poles must be analysed together. Not every physical-strip pole introduces a new particle: on-shell multiparticle processes can also generate poles through the Coleman--Thun mechanism \cite{Coleman:1978kk} (see also \cite{Dorey:1996gd}). A genuine bound state must be included in the asymptotic spectrum, and its scattering amplitudes must satisfy the bound-state bootstrap.
    \item $\theta_p=\lambda_p-\ri u_p$, with $0<u_p<\pi$ and $\lambda_p>0$. Such a pole lies on the unphysical sheet reached through the two-particle cut and is of \emph{resonance} type. Defining its complex centre-of-mass energy by $\mathcal{M}_p=M_p-\ri\Gamma_p/2$, one has
    \begin{equation}
        \mathcal{M}_p = 2M \cosh\rbr{\frac{\lambda_p - \ri u_p}{2}}\;,\qquad \begin{cases}
            M_p = 2M \cosh\rbr{\lambda_p/2} \cos\rbr{u_p/2}\;,\\[.2cm]
            \Gamma_p = 4M \sinh\rbr{\lambda_p/2} \sin\rbr{u_p/2}>0
        \end{cases}\;.
    \end{equation}
    The pole contribution evolves as $\exp\rbr{-\ri M_p t-\Gamma_p t/2}$. For an isolated narrow resonance this gives the usual lifetime $\Gamma_p^{-1}$. The pole with real part $-\lambda_p$ is the conjugate partner required by real analyticity, rather than a physical exponentially growing state. Note that such a pole in the unphysical strip need not admit an interpretation as a metastable particle. In particular, its location alone does not guarantee $M_p>2M$ or a resolved resonance. A necessary condition for the interpretation of a resonance pole as a proper metastable particle is that $M_p>2M$ or $M_{p^\star}>2M$, where $p^\star$ denotes the crossed partner of the pole $\theta_p$. See Figure~\ref{fig:metastable_region_of_validity} for a sketch of the region where these inequalities are satisfied. The interpretation of a resonance-type pole as a metastable state is more subtle than what we have the space to elaborate on here. We direct the interested reader to \cite{Doroud:2018szp} and to the papers \cite{ntft,smatrix,CastroAlvaredo:1999em,CastroAlvaredo:2000ag, julian,Mussardo:1999ee,Castro-Alvaredo:2001yqz} where the $S$-matrices of interacting theories possessing resonance poles were  investigated.
    \item $\theta_p=-\ri u_p$, with $0<u_p<\pi$. This is conventionally called a \emph{virtual-state} or \emph{antibound-state} pole, and appears together with its crossed counterpart, also located on the unphysical strip's imaginary axis. Its centre-of-mass energy and relative momentum are
    \begin{equation}
        E_p=2M\cos\rbr{u_p/2}>0\;,
        \qquad k_p=-\ri M\sin\rbr{u_p/2}\;.
    \end{equation}
    The energy lies below the two-particle threshold, $0<E_p<2M$ and, in the asymptotic two-body wavefunction, the outgoing factor $\exp\rbr{\ri k_p\abs{x}}$ grows exponentially, so it does not define a normalisable asymptotic state.  For comparison, a bound-state pole at $+\ri u_p$ has the opposite sign of the imaginary momentum and thus a decaying asymptotic wavefunction which determines a normalisable asymptotic state. Seen as a limiting case of the the resonance poles discussed above, virtual states have infinite lifetime and even if they are not asymptotic states they can have measurable effects on near-threshold scattering such as rapid variations of the scattering phase, changes in wave-packet time delays, and shifts of finite-volume two-particle energy levels. See e.g. \cite{Mukhamedzhanov:2009de,Matuschek:2020gqe}. These kinds of poles also occur in the family of theories studied in \cite{ntft, smatrix,CastroAlvaredo:1999em, CastroAlvaredo:2000ag,julian} when the so-called resonance parameter(s), that is the real part of the resonance poles, are set to zero.
\end{itemize}
Crossing and real analyticity relate the poles at $\theta_p$, $\ri\pi-\theta_p$ and $-\theta_p^{\ast}$, while unitarity requires a zero at $-\theta_p$, with periodic and crossed images understood. These related singularities must not be counted as independent particle species.

If there is exactly one stable species, a direct-channel bound state must have mass $M_p=M$, which fixes $u_p=2\pi/3$. This is the self-fusion or $\varphi^3$ possibility, accompanied by a crossed pole at $\ri\pi/3$ and the additional bootstrap equation
\begin{equation}
    S\rbr{\theta}=S\rbr{\theta+\ri\pi/3}S\rbr{\theta-\ri\pi/3}\;.
\label{eq:self_fusion_bootstrap}
\end{equation}
This case is famously realised in the Bullough--Dodd theory.\footnote{The scaling Lee--Yang model also exhibits self-fusion, but it is non-unitary: its direct-channel residue does not obey the positive-residue condition stated above.} In the present work we exclude self-fusion and restrict our attention to amplitudes with no poles in the physical strip.
Within this class, and assuming finitely many poles per $2\pi\ri$ period, a general parametrisation is
\begin{equation}
    S\rbr{\theta}=-\Phi\rbr{\theta}{\sf E}\rbr{\theta}\;,
    \label{generalSmatrix1}
\end{equation}
where
\begin{equation}
    \Phi\rbr{\theta}=\prod_{p=1}^N
    \frac{\sinh\theta_p+\sinh\theta}{\sinh\theta_p-\sinh\theta}\;,
    \qquad {\rm Im}\,\theta_p\in\rbr{-\pi,0}\;,
    \qquad \forall p=1,\ldots,N\;,
\label{eq:rational_CDD_factor}
\end{equation}
and the zero-free entire factor can be written as
\begin{equation}
    {\sf E}\rbr{\theta}=\exp\rbr{-\ri\sum_{s\in2\mathbb{N}-1}a_s\sinh\rbr{s\theta}}\;,
    \qquad a_s\in\mathbb{R}\;.
\label{eq:exponential_CDD_factor}
\end{equation}
The series in the exponent is required to converge locally uniformly throughout the complex rapidity plane. Real analyticity further requires the set of poles $\cbr{\theta_p}_{p=1}^N$ to be invariant under the map $\theta\mapsto-\theta^{\ast}$. Amplitudes with infinitely many poles require an appropriately convergent product and are not covered by the finite product \eqref{eq:rational_CDD_factor}. The scalar ambiguity in factorised scattering was studied early on in \cite{Mitra77}, while the product and entire-factor parametrisation is discussed in \cite{Camilo:2021gro,Cordova:2021fnr}. We refer to $\Phi\rbr{\theta}$ as a \emph{rational CDD factor} and to ${\sf E}\rbr{\theta}$ as an \emph{exponential CDD factor}.

For nonsingular parameters, $\Phi\rbr{0}={\sf E}\rbr{0}=1$, so $S\rbr{0}=-1$. A two-body scattering amplitude with this property is conventionally called \emph{fermionic} in the Bethe-ansatz description. An amplitude with opposite sign at zero rapidity is conversely referred to as \emph{bosonic}. It is important to stress that these terms refer to the nature of the threshold scattering and the corresponding Bethe-state counting. They do not by themselves identify the statistics of local fields. In this work we choose to focus on fermionic scattering amplitudes and to consider bosonic amplitudes as a singular limits of fermionic ones. In fact, selecting one of the poles $\theta_p$ and sending it to zero $\theta_p\to0$, the corresponding factor in \eqref{eq:rational_CDD_factor} tends to $-1$ for fixed $\theta\neq0$. In this sense, a bosonic scattering amplitude with $N$ resonance poles behaves as a fermionic one with $N+1$ resonance poles. One should however be careful, since the limit $\theta_p\to0$ is nonuniform at $\theta=0$. The associated change in the TBA description must therefore be treated explicitly; see \S4 of \cite{Cordova:2021fnr}.

The \emph{$N$CDD models} considered here \cite{Camilo:2021gro} are the fermionic scattering theories obtained by setting ${\sf E}\rbr{\theta}=1$:
\begin{equation}
    S_N\rbr{\theta} \equiv -
    \prod_{p=1}^N \frac{\sinh\theta_p+\sinh\theta}{\sinh\theta_p-\sinh\theta}\;,
    \qquad {\rm Im}\,\theta_p\in\rbr{-\pi,0}\;,
    \qquad \forall p=1,\ldots,N\;,
\label{eq:$N$CDD_S_matrix}
\end{equation}
where $N$ is a positive integer and the parameters obey real analyticity\footnote{Although this is not an issue for the $N$CDD models, in theories which are not time-reversal invariant, real analyticity is replaced by the more general condition of hermitian analyticity, see \cite{Miramontes:1999gd}.}. Here $N$ counts elementary crossing-symmetric pairs, rather than individual rapidity-plane poles. Each factor has poles at $\theta_p$ and $-\ri\pi-\theta_p$ in the lower strip; these coincide at $\theta_p=-\ri\pi/2$, producing a double pole. Real analyticity  allows for three types of building block: a purely imaginary $\theta_p$; a parameter with ${\rm Im}\,\theta_p=-\pi/2$ and nonzero real part; or a pair of generic off-axis parameters $\theta_p$ and $-\theta_p^{\ast}$. If their respective numbers are $n_{\rm v}$, $n_{\rm r}$ and $n_{\rm c}$, then $n_{\rm v}+n_{\rm r}+2n_{\rm c}=N$. Consequently, the number of generic pole-configuration families at fixed $N$ is
\begin{equation}
    \nu\rbr{N}=\sum_{j=0}^{\lfloor N/2\rfloor}\rbr{N-2j+1}
    =\begin{cases}
        \dfrac{N+1}{2}\dfrac{N+3}{2} & N\in2\mathbb{N}-1 \\[.3cm]
        \rbr{\dfrac{N}{2}+1}^2 & N\in2\mathbb{N}
    \end{cases}\;.
\label{eq:number_of_models}
\end{equation}
Each family contains continuously many amplitudes. The families can meet at degenerate parameter values, so $\nu\rbr{N}$ does not count isolated models or disconnected components of parameter space. For $N=1$, the two families are the \emph{sinh-Gordon} and \emph{staircase} scattering amplitudes \cite{Zamolodchikov:1992ulx}, with, respectively, $\theta_1=\ri u_1$, $-\pi<u_1<0$, and $\theta_1=\theta_0-\ri\pi/2$, $\theta_0\in\mathbb{R}$. They meet at $\theta_1=-\ri\pi/2$. For fixed finite parameters, their standard TBA solutions extend to arbitrarily small positive size and have ultraviolet effective central charge $c_{\rm eff}=1$. The staircase model additionally exhibits intermediate plateaux near the central charges of unitary minimal models when $\abs{\theta_0}$ is large \cite{Zamolodchikov:1992ulx}.

To fix the thermodynamic conventions, let $R$ denote the \emph{circumference}, rather than the radius, of the spatial circle, and let $E\rbr{R}$ denote the finite-size ground-state energy with the infinite-volume bulk-energy term subtracted. Exchanging the two cycles of an Euclidean torus relates it to the bulk-subtracted thermal free-energy density $f\rbr{T}$ on the infinite line
\begin{equation}
    f\rbr{1/R}=\frac{E\rbr{R}}{R}\;,
\label{eq:thermal_free_energy_convention}
\end{equation}
where the radius is interpreted as an inverse temperature $R=1/T$. These quantities are directly related to the expectation values of the components of the energy-momentum tensor $T_{\mu\nu}$
\begin{equation}
    \mathcal{E}\rbr{R} \doteq \left\langle T_{xx} \right\rangle =  \frac{d}{dR}E(R)\;,\qquad \mathcal{P}\rbr{R} = - \left\langle T_{yy} \right\rangle = - f(1/R)\;,
\label{stress-energy-components}
\end{equation}
where $\mathcal{E}$ and $\mathcal{P}$ are the system's thermodynamic energy density and pressure, respectively. Let us explicitly note down the trace relation
\begin{equation}
    \left\langle T_\mu^{\phantom{\mu}\mu} \right\rangle \equiv \mathcal{E} - \mathcal{P} = \frac{1}{R} \frac{d}{dR}\Big(R E(R)\Big)\;.
\label{stress-energy-trace}
\end{equation}
as it will be useful momentarily.

The TBA \cite{Yang:1968rm,Zamolodchikov:1989cf} gives, for a conformal ultraviolet limit,
\begin{equation}
    E\rbr{R}\underset{R\to0^+}{\sim}-\frac{\pi}{6R}c_{\rm eff}\;,
\label{eq:Casimir_behaviour}
\end{equation}
up to subleading terms, which may include logarithmic corrections. For a unitary CFT with the identity as its lowest state, $c_{\rm eff}=c$; more generally, $c_{\rm eff}=c-24h_{\min}$ when the lowest conformal weights obey $h_{\min}=\bar h_{\min}$. More precisely, the universal statement is
\begin{equation}
    \lim_{r\to 0} R E(R) = - \frac{\pi c_{\rm eff}}{6}\;,
\end{equation}
where $r = M R$ is the dimensionless scaling variable which plays the role of an ``RG time'', with $r\to0$ representing the ultraviolet limit of the system. To investigate what happens to the energy density and pressure in this limit, it is convenient to look at the dimensionless quantities
\begin{equation}
    \tilde{\mathcal{E}}\rbr{r} \doteq R^2 \mathcal{E}\rbr{R}\;,\qquad \tilde{\mathcal{P}}\rbr{r} \doteq R^2 \mathcal{P}\rbr{R}\,,
    \label{PEtilde}
\end{equation}
which have a finite UV limit
\begin{equation}
    \lim_{r\to0} \tilde{\mathcal{E}}\rbr{r} = \lim_{r\to0} \tilde{\mathcal{P}}\rbr{r} = \frac{\pi c_{\rm eff}}{6}\;.
\end{equation}
We see that in the UV limit, the theory obeys the conformal equation of state
\begin{equation}
    \tilde{\mathcal{E}}\rbr{0} = \tilde{\mathcal{P}}\rbr{0}\;.
\label{EoS-CFT}
\end{equation}
An equivalent statement is that the dimensionless stress-energy tensor trace vanishes in the $r\to0$ limit
\begin{equation}
    \lim_{r\to0} \rbr{R^2 \left\langle T_{\mu}^{\phantom{\mu}\mu}\right\rangle} = 0\;.
\label{local-conformal-invariance}
\end{equation}
The Casimir behaviour \eqref{eq:Casimir_behaviour} also implies a \emph{Cardy growth} \cite{Cardy:1986ie} of the density of states. For states on a spatial circle of circumference $L$, with physical energy $E$ and density $\rho_L\rbr{E}$ summed over momenta, the result is
\begin{equation}
    \log\sbr{\rho_L\rbr{E}} \underset{E\to\infty}{\sim} \sqrt{\frac{2\pi c_{\rm eff}LE}{3}}\;.
\label{eq:Cardy_growth}
\end{equation}
Indeed, on a torus of circumferences $R$ and $L$, the Casimir behaviour \eqref{eq:Casimir_behaviour} implies the following behaviour of the partition function $\log Z_L\rbr{R}\sim\pi c_{\rm eff}L/\rbr{6R}$. Taking the inverse-Laplace transform around the saddle $R=\sqrt{\pi c_{\rm eff}L/\rbr{6E}}$ produces \eqref{eq:Cardy_growth}. 

For $N>1$, the cited TBA investigations instead provide evidence for a finite-size obstruction: the branch connected to the dilute massive theory at large $R$ meets a second real branch at a positive circumference $R_{\rm c}>0$. Near the turning point, the observed behaviour is
\begin{equation}
    E_{\pm}\rbr{R}=E_{\rm c}\pm A\sqrt{R-R_{\rm c}}+O\rbr{R-R_{\rm c}}\;,
    \qquad A\neq0\;.
\label{eq:TBA_square_root}
\end{equation}
This behaviour was studied in detail for the $2$CDD models in \cite{Camilo:2021gro} and for further families in \cite{Cordova:2021fnr}. From a thermodynamic point of view, the square-root branching point $R_{\rm c} = 1/T_{\rm c}$ is interpreted as a limiting inverse temperature of the canonical theory and it has the interpretation of a \emph{Hagedorn singularity} \cite{Hagedorn:1965st}. Mathematically, one can interpret $R_{\rm c}$ as the abscissa of convergence of the Laplace transform
\begin{equation}
    Z_L\rbr{R} = \int \mathrm{d}E \, \rho_L\rbr{E} e^{-RE}\;,
\label{eq:thermal_partition_function}
\end{equation}
which, under the usual regularity assumptions, requires a linear asymptotic growth of the density of states
\begin{equation}
    \log\sbr{\rho_L\rbr{E}} \underset{E\to\infty}{\sim} R_{\rm c}E\;.
\label{eq:Hagedorn_growth}
\end{equation}
Such growth is incompatible with an ordinary, Wilsonian UV fixed point and is seen to occur in string theory \cite{Alvarez:1985fw,Bowick:1985az,Bowick:1989us,Barbon:2004dd} and in the $\TTb$ deformation of two-dimensional QFTs \cite{Smirnov:2016lqw,Cavaglia:2016oda,Dubovsky:2017cnj,Barbon:2020amo}. This kind of behaviour in single-particle factorised scattering theories was already observed in \cite{Zamolodchikov:1992ulx}, where the author remarked that multiplying the staircase model scattering amplitude by a generic CDD factor produces a model in which the numerical solution of the TBA equations breaks down below some positive value $R_{\rm c}$ of the radius $R$. Investigation of the region $R\gtrsim R_{\rm c}$ strongly indicated the presence of a square-root singularity. A similar observation was made in \cite{Mussardo:1999aj}, where a bosonic version of the sinh-Gordon TBA was studied. Both models observed in \cite{Zamolodchikov:1992ulx} and \cite{Mussardo:1999aj} belong to the family of $N$CDD models, though the latter is only achieved through a singular limit.

We find it important to stress that, contrary to theories whose $S$-matrices contains exponential CDD factors, such as $\TTb$-deformed integrable QFTs, the $N$CDD models present no abnormal growth of the scattering phase at large $\abs{\theta}$. This indicates that the appearance of a Hagedorn temperature is not tied to the large-rapidity behaviour of the scattering phase, but rather to how the latter influences the density of states of the theory. The observation that the Hagedorn transition must be related to the rapid growth of the density of states caused by an attractive interaction dates back to the original work of Hagedorn \cite{Hagedorn:1965st} and was presented in \cite{Dubovsky:2018dlk} as an interpretation of the ground-state energy behaviour in $\TTb$-deformed theories. Furthermore, in \cite{Cordova:2021fnr} it was shown that -- in the special case of a factorised scattering theory with a single stable particle -- the existence of a square-root singularity in the ground-state energy is only possible if the $2$-body scattering amplitude presents two or more resonance poles. This agrees with the well known fact that a positive phase-shift derivative results in an increase of the density of states \cite{Lo:2017sde}.
\begin{figure}[ht]
    \centering
    \includegraphics[width=0.7\linewidth]{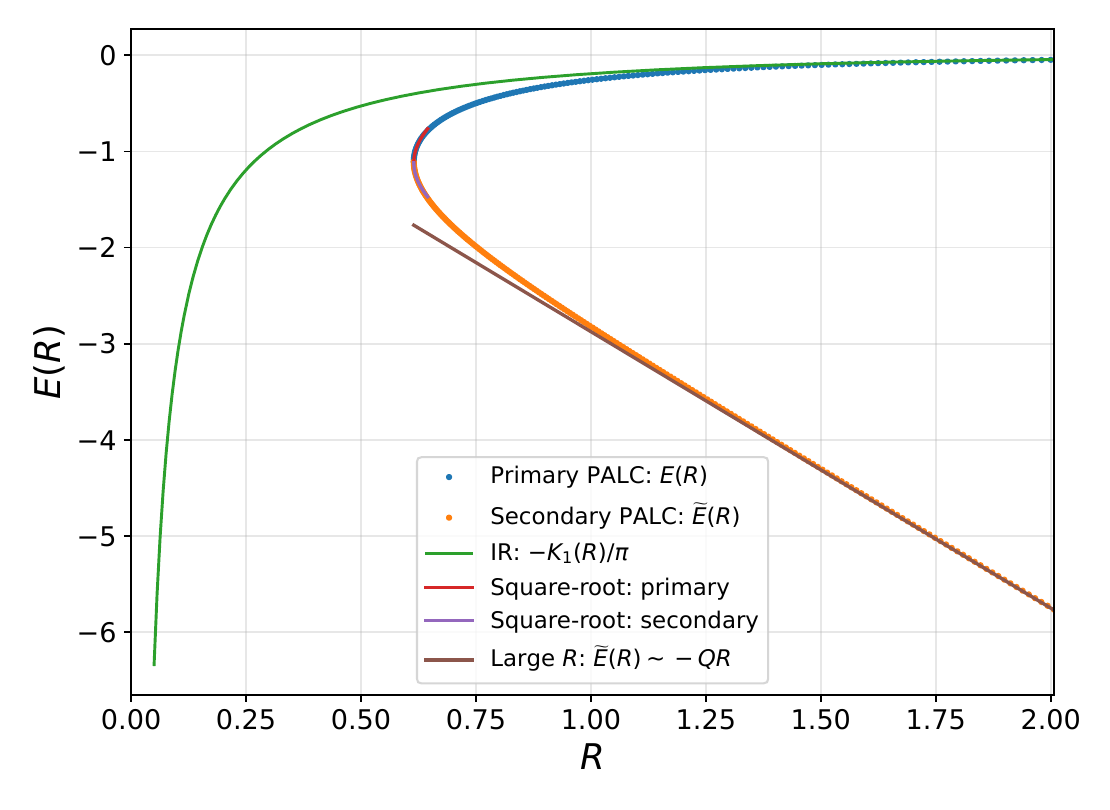}
    \caption{ground-state energy of the $2$CDD model at $\theta_0=1/2$ and $\gamma=3 \pi/20$ reproducing the result of \cite{Camilo:2021gro}. The primary and secondary TBA branches are obtained by pseudo-arclength continuation (PALC), see Appendix \ref{PALC-theory}. The Figure displays in a single plot the three main regimes of the solution: the infrared approximation on the primary branch, the square-root descriptions of the two branches near the fold and the large-$R$ linear asymptote on the secondary branch.}
    \label{PALC-benchmark-1}
\end{figure}

\begin{figure}[ht]
    \centering
    \includegraphics[width=0.65\linewidth]{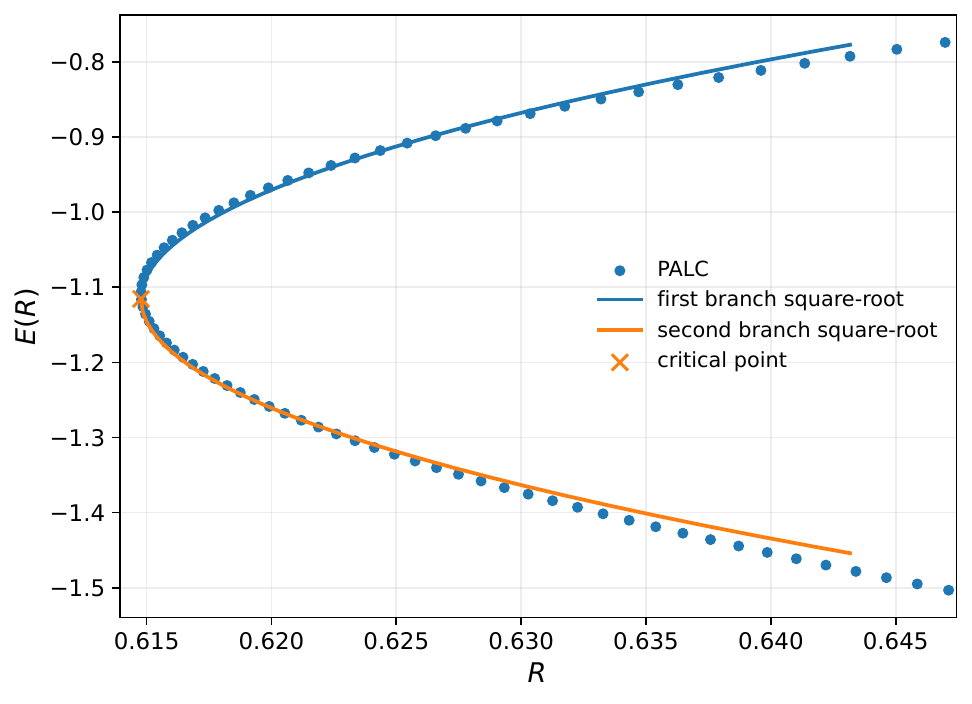}
    \caption{Local structure of the fold at  $\theta_0=1/2$ and $\gamma=3 \pi/20$. The PALC points (see Appendix \ref{PALC-theory}) on the primary and secondary branches merge at $R_c \simeq 0.61477$ and are compared with the corresponding local square-root expansions.}
    \label{PALC-benchmark-zoom}
\end{figure}

\subsection{The multi-valued ground-state energy}

The TBA approach yields the ground-state energy $E\rbr{R}$ in terms of solutions $\varepsilon_a\rbr{\theta}$ -- called \emph{pseudo-energies} -- to a set of non-linear integral equations whose only inputs are the dispersion relation \eqref{eq:relat_dispersion_relation} and the $2$-body scattering amplitudes. For the $N$CDD models, which have a single, relativistic, stable species of particle, we have only one pseudo-energy $\varepsilon\rbr{\theta}$, satisfying the equation
\begin{equation}
    \varepsilon\rbr{\theta} = R \,e\rbr{\theta} - \sbr{\varphi \ast L\sbr{\varepsilon}}\rbr{\theta}\;,
\label{eq:TBA_eq}
\end{equation}
where $e\rbr{\theta}=M\cosh\theta$ is the single particle energy, the symbol $\ast$ denotes a convolution along the real line 
\begin{equation}
    \sbr{f\ast g}\rbr{\theta} \doteq \intop_{\mathbb{R}} f\rbr{\theta - \theta'} g\rbr{\theta'}\,\frac{d\theta'}{2\pi} \equiv \intop_{\mathbb{R}} f\rbr{\theta'} g\rbr{\theta - \theta'}\,\frac{d\theta'}{2\pi}\;,
\end{equation}
and
\begin{equation}
    L\sbr{\varepsilon}\rbr{\theta} \doteq  \log\sbr{1 + e^{-\varepsilon\rbr{\theta}}}\;,\qquad \varphi\rbr{\theta} \doteq \frac{1}{\ri}\frac{d}{d\theta}\log S_N\rbr{\theta}\;.
\end{equation}
Once a solution to \eqref{eq:TBA_eq} is found, the finite-size ground-state energy can be computed as
\begin{equation}
    E\rbr{R} = - \intop_{\mathbb{R}} e\rbr{\theta} L\sbr{\varepsilon}\rbr{\theta} \frac{d\theta}{2\pi}\;.
\label{eq:TBAgs-energy}
\end{equation}
Equations of the type \eqref{eq:TBA_eq} are known in the mathematics literature as \emph{Hammerstein equations}. It is a standard result that a sufficient condition for the uniqueness of solutions to these types of equations is that they should be \emph{contractions} on an appropriate space of functions. In the specific case we are dealing with -- in which the  function $L\sbr{\varepsilon}$ is a non-linear, decreasing function of $\varepsilon$, and the kernel $\varphi\rbr{\theta}$ is symmetric and everywhere positive, {due to the absence of bound-state poles and the restricted rational CDD construction} -- the contraction condition can be cast as a bound on the constant Fourier component of the kernel \cite{Fring:1999mn} (see also \cite{Hilfiker:2017jqg} for more general cases)
\begin{equation}
    \hat{\varphi}\rbr{\omega=0} \equiv \intop_{\mathbb{R}} \varphi\rbr{\theta}\,\frac{d\theta}{2\pi} \leq 1\;.
\end{equation}
Whenever this condition is satisfied, the TBA equation \eqref{eq:TBA_eq} admits a unique solution. Note that, given the definition of the kernel $\varphi$ as the logarithmic derivative of the scattering amplitude, its constant Fourier component counts the number of elementary crossing-symmetric CDD blocks, counted with multiplicity\footnote{Given the $2\pi\ri$ symmetry of $S_N\rbr{\theta}$, by the argument principle $\hat{\varphi}\rbr{0}$ is equal to the half-difference between the number of zeros and the number of poles contained inside the strip $0<{\rm Im}\rbr{\theta}<\pi$. Since zeros in this strip are in one-to-one correspondence with poles in the unphysical strip $-\pi<{\rm Im}\rbr{\theta}<0$, and due to the absence of bound states, one concludes that $\hat{\varphi}\rbr{0}$ counts the number of CDD blocks in the scattering amplitude.} in $S_N\rbr{\theta}$. Hence the contraction condition becomes simply $N\leq1$. This is the mathematical reason for which sinh-Gordon and the staircase models possess a single-valued ground-state energy $E\rbr{R}$ as a function of $R>0$.

\begin{figure}
\begin{center}
\includegraphics[width=0.8\textwidth]{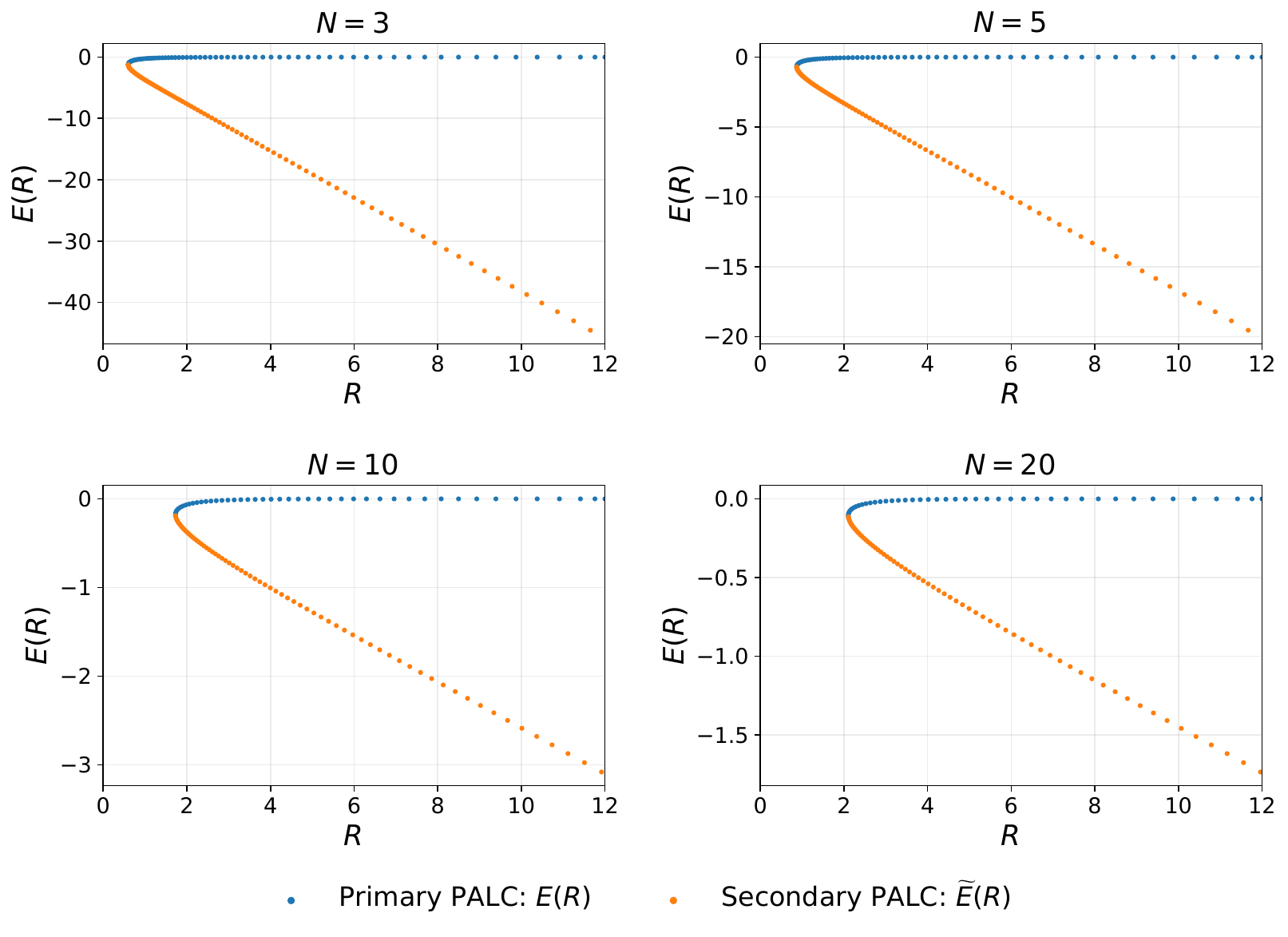}
\caption{PALC plot for the $N$CDD model for $N=3,5,10,20$ with randomly chosen parameters. See Appendix \ref{PALC-theory} for details on the PALC method and its numerical implementation.}
\label{NCDDmodel-PALC}
\end{center}

\end{figure}

\begin{figure}[t]
\begin{center}
\includegraphics[width=0.7\textwidth]{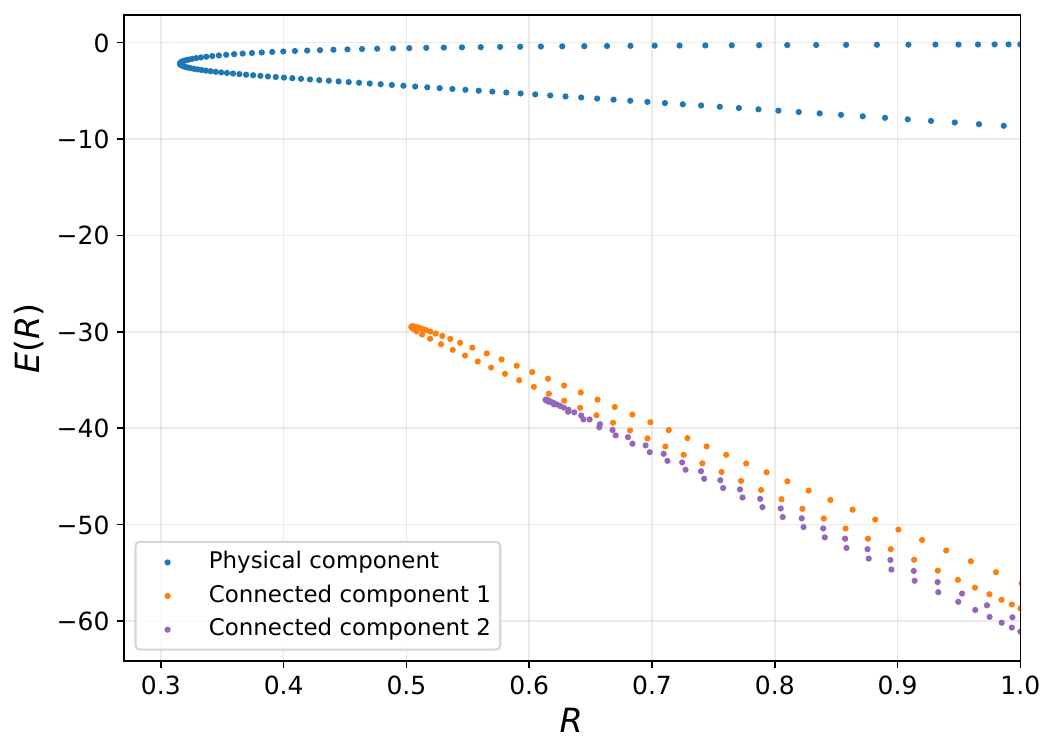}
\caption{ground-state energy of a $4$CDD model with $S$-matrix poles placed symmetrically about the negative imaginary axis. We see that there are three distinct connected components. One of them, that we dub the ``physical component'' connects the standard IR asymptotic behaviour $E\rbr{R}\underset{R\to\infty}{\sim} - \sqrt{M/(2\pi R)} e^{-MR}$ with a linear asymptotic \eqref{eq:second_branch_asymptotics} with $Q\approx 8.6420(6)$, through a square-root branching point at $R^{(1)}_\ast \approx 0.3155(7)$. The other two components connect two distinct linear asymptotic behaviours, one on the upper branch and one on the lower one -- respectively with $\rbr{Q_{\rm up},Q_{\rm down}} \approx \rbr{55.94(0),58.57(6)}$ and $\rbr{Q_{\rm up},Q_{\rm down}} \approx \rbr{60.00(8),61.13(8)}$ -- through square-root branching points located at $R^{(2)}_\ast \approx 0.5044(1)$ and $R^{(3)}_\ast \approx 0.6136(6)$.}
\label{4CDDmodel}
\end{center}

\end{figure}

For $N> 1$ we are not guaranteed to have a unique solution. In fact, numerical evidence for various parameter choices, in the cases $N=2$ \cite{Camilo:2021gro} and $N\to\infty$ \cite{Cordova:2021fnr} -- the \emph{elliptic sinh-Gordon model} -- shows the existence of at least two distinct solutions $\varepsilon\rbr{\theta}$ to \eqref{eq:TBA_eq}. We have independently performed several numerical experiments for various values of $N>1$ and different choices of the parameters $\theta_p$ in \eqref{eq:$N$CDD_S_matrix}. In all cases -- a selected choice of which is collected in figure \ref{NCDDmodel-PALC} -- we see the same qualitative situation: the TBA equation \eqref{eq:TBA_eq} admits two independent solutions, real for $R>R_{\rm c}>0$, merging at $R=R_{\rm c}$ and complex for $0<R<R_{\rm c}$. One should refrain, however, to conclude from this evidence that, seen as functions of $R$, the solution $\varepsilon\rbr{\theta}$ and the ground-state energy $E\rbr{R}$ are \emph{double-valued}. Indeed in figure \ref{4CDDmodel} is portrayed a specific example in which these functions are actually at least \emph{6-valued}. This case -- unlikely to be the only one in which $E\rbr{R}$ is $n$-valued with $n>2$ -- is a $4$CDD model with $S$-matrix poles symmetrically placed about the negative imaginary axis, at positions $\theta_{1,2} = \pm 3.98 - 0.155 \ri$ and $\theta_{3,4} = \pm 4.02 - 0.165 \ri$. From the figure, we see that the real branches of the ground-state energy are arranged in three mutually disconnected components -- at least for the values of $R$ we explored numerically -- all three having a square-root branching point at different critical values of $R$, respectively $R^{(1)}_{\rm c} \approx 0.3155(7)$, $R^{(2)}_{\rm c} \approx 0.5044(1)$, and $R^{(3)}_{\rm c} \approx 0.6136(6)$. The component with the smallest critical radius has the same qualitative features seen in figure \ref{NCDDmodel-PALC}: it connects the usual IR exponential asymptotic
\begin{equation}
    E\rbr{R}\underset{R\to\infty}{\sim} -\frac{M}{\sqrt{2\pi M R}} e^{-M R}\sbr{1 + O\rbr{(MR)^{-1}}} + O\rbr{M e^{-2MR}/\sqrt{M R}}\;,
\label{eq:standard_IR_asymptotic}
\end{equation}
with an exotic linear asymptotic behaviour that we will describe in more details below. The remaining two components, on the other hand, connect two linear IR asymptotics with different slopes. 

Given its non-linear nature, the innocent-looking single-particle TBA equation \eqref{eq:TBA_eq} can have solutions with a remarkably complicated dependence on $R$. Numerical evidence for a handful of parameter choices hardly constitutes a proof of uniqueness of the specific observed behaviours and cannot rule out the existence of parameter subspaces on which critical points of more complicated nature than the observed square-root type can arise. Establishing rigorously the conditions for the existence of multiple solutions, along with their nature and physical interpretation is thus a remarkably intricate endeavour, well beyond the scope of this work, that we postpone for future investigations. Still, we wish to supplement the numerical evidence we presented with a couple of arguments.

\subsubsection{Complex solutions to the constant \texorpdfstring{$Y$}{Y}-system}

One of the signals that is taken as an indication of the existence of a proper UV fixed point is the fact that in the $R\to0$ limit, the solution of the TBA equation develops a real, wide, constant\footnote{Note that this limiting root can be $-\infty$, as is the case for the $N=1$ cases. More appropriately, one should look at the function $Y\rbr{\theta}/\rbr{1+Y\rbr{\theta}} = 1/\rbr{1+e^{\varepsilon\rbr{\theta}}}$, which, for TBA solutions in $\mathbb{R}\cup\cbr{\pm\infty}$, is always contained in the interval $\sbr{0,1}$.} plateau centred around $\theta = 0$. This is a fundamental assumption of the \emph{dilogarithm trick} \cite{tsvelick1983exact,Zamolodchikov:1989cf} which yields the exact UV central charge in terms of the constant value of this plateau. Practically, one introduces the function $Y\rbr{\theta} = e^{-\varepsilon\rbr{\theta}}$ and assumes that it approaches a constant, real value as $R\to0$: $\lim_{R\to0} Y\rbr{\theta} = Y_0$. This constant must solve the $R=0$ TBA, which turns into an algebraic equation
\begin{equation}
    \log Y_0 = \Omega \log\rbr{1+Y_0}\quad \Longrightarrow \quad Y_0 = \rbr{1 + Y_0}^{\Omega}\;,\qquad \Omega \doteq \intop_{\mathbb{R}} \varphi\rbr{\theta}\,\frac{d\theta}{2\pi} = N\;.
\end{equation}
Then through some manipulation of the expression \eqref{eq:TBAgs-energy} for the ground-state energy, one can show that its $R\to0$ limit takes the form
\begin{equation}
    c \doteq -\frac{6}{\pi} \lim_{R\to 0} R E\rbr{R} = \frac{6}{\pi^2}{\sf L}\rbr{\frac{Y_0}{1+Y_0}}\;,
\end{equation}
where ${\sf L}$ is the Rogers' dilogarithm
\begin{equation}
    {\sf L}\rbr{x} \doteq {\rm Li}_2\rbr{x} + \frac{1}{2} \log x\,\log\rbr{1 - x}\;.
\end{equation}
This function is real and increasing for $x\in\sbr{0,1}$, with ${\sf L}\rbr{0} = 0$ and ${\sf L}\rbr{1} = \pi^2/6$, and otherwise complex. In turn, this means that the UV central charge $c\rbr{0}$ is real for $Y_0\in\mathbb{R}_+\cup\{0,\infty\}$.

Notice that the constant $Y$-system
\begin{equation}
    Y_0 = \rbr{1 + Y_0}^N\;,
\label{eq:constant_Y_system}
\end{equation}
{only has a real, non-negative solution for $N=0$ corresponding to the \emph{free fermion} with $Y_0 = 1$, $c = 1/2$ and a limiting root for $N=1$, corresponding to one of the $1$CDD models -- either sinh-Gordon, the staircase or the free boson\footnote{The free boson $S$-matrix $S\rbr{\theta} = 1$ can be obtained from a $1$CDD $S$-matrix $S_1\rbr{\theta} = - \frac{\sinh\theta_1 + \sinh\theta}{\sinh\theta_1 - \sinh\theta}$ by taking the limit $\theta_1\to0$. Hence the free boson behaves -- for what concerns the resonance poles -- as a $1$CDD model.} models -- that is $Y_0 = \infty$, $c = 1$. }

For $N>1$ there exist no solution to \eqref{eq:constant_Y_system} with vanishing phase. This result is in contradiction with the starting hypothesis of the existence of a real, constant plateau in the solution to the TBA for $R\to 0$, thus making the whole dilogarithm argument inapplicable. On the other hand, it also suggests that there might be a critical value $R_{\rm c} >0$ such that the solutions to the TBA become complex for $R<R_{\rm c}$.

\subsubsection{Two different types of large \texorpdfstring{$R$}{R} behaviours}

Now let us consider the IR regime $R\to\infty$. In order for the TBA equation to remain valid, the terms $\varepsilon$ and $\sbr{\varphi\ast L\sbr{\varepsilon}}$ must somehow balance the driving term $R \,e(\theta)$. As shown in \cite{Camilo:2021gro}, there are two possibilities\footnote{For clarity, here we explicitly show the $R$-dependence of the various functions. Later, when not needed, we will drop it. We also use a tilde to distinguish the two behaviours.}
\begin{itemize}
    \item Standard asymptotics 
    \begin{equation}
        \varepsilon\rbr{\theta\vert R} \underset{R\to\infty}{\sim} R \, e\rbr{\theta} + O\rbr{e^{-MR}/\sqrt{MR}}\;,
    \label{eq:standard_asymptotic}
    \end{equation}
    This implies the usual single-particle IR behaviour \eqref{eq:standard_IR_asymptotic} which, when pushed further, produces the virial expansion of $E\rbr{R}$ expected for large $R$. This limiting behaviour does not come with any condition: it is always available to solutions of the TBA equation. One important fact to remark is that this behaviour is unique: once the leading term of \eqref{eq:standard_asymptotic} is fixed, all the subleading terms are uniquely specified recursively. In light of the multi-branch structure we see in figure \ref{NCDDmodel-PALC}, this uniqueness implies that only one of the branches is allowed to have a standard IR asymptotic behaviour.
    \item Non-standard asymptotics
    \begin{equation}
        \tilde{\varepsilon}\rbr{\theta\vert R} \underset{R\to\infty}{\sim} - R \, q\rbr{\theta} + g\rbr{\theta\vert R}\;,
    \label{eq:non_standard_asymptotics}
    \end{equation}
    where $\lim_{R\to\infty}g\rbr{\theta\vert R}/R=0$ and $q\rbr{\theta}$ satisfies the linear equation
    \begin{equation}
        q\rbr{\theta} = - e\rbr{\theta} + \intop_{\Theta\subset\mathbb{R}} \varphi\rbr{\theta - \theta'} q\rbr{\theta'}\,\frac{d\theta'}{2\pi}\;,\qquad \begin{cases}
            q\rbr{\theta} > 0 & \theta \in \Theta \\
            q\rbr{\theta} = 0 & \theta \in \partial\Theta \\
            q\rbr{\theta} < 0 & \theta \in \mathbb{R}\setminus\Theta
        \end{cases}\;.
    \label{eq:small_q_eq}
    \end{equation}
    Here $\Theta$ is a compact, non-empty subset of $\mathbb{R}$ to be determined self-consistently by the above equation. In \cite{Camilo:2021gro} it was shown that this behaviour is only allowed when $\Omega = N>1$, agreeing with the earlier discussion on the lack of uniqueness of the TBA equation. Such a behaviour gives rise to a linear growth of the ground-state energy
    \begin{equation}
        \tilde{E}\rbr{R} \underset{R\to\infty}{\sim} - Q R\;,\qquad Q \doteq \intop_{\Theta} e\rbr{\theta} q\rbr{\theta}\,\frac{d\theta}{2\pi} > 0\;.
        \label{SecondBranch1}
    \end{equation}
    This type of IR asymptotic behaviour is \emph{not unique}. In fact, while the integral equation in \eqref{eq:small_q_eq} is linear, the consistency conditions that determine the subset $\Theta$ are highly non-linear and this problem can admit, in principle, multiple solutions.
\end{itemize}
The analysis of the second possible behaviour was pushed further in \cite{Cordova:2021fnr}, where it was established that the correction to the linear behaviour is of order $R^{-3}$, rather than being of order $R^{-1}$ as expected:
\begin{equation}
    \tilde{E}\rbr{R} \underset{R\to\infty}{=} - Q R - \frac{\pi}{6} \frac{1}{R^3} \rbr{\frac{g_1\rbr{\theta}}{q'\rbr{\theta}} - \frac{7\pi^2}{30}\frac{q''\rbr{\theta}}{q'\rbr{\theta}^3}}\Bigg\vert_{\theta\in\partial\Theta} + O\rbr{R^{-5}}\;,
\label{eq:second_branch_asymptotics}
\end{equation}
where $g_1\rbr{\theta}$ -- the first coefficient of the expansion of $g\rbr{\theta\vert R}$ in series of $R^{-1}$ -- solves the linear equation
\begin{equation}
    g_1\rbr{\theta} = \frac{\pi}{12} \rbr{\frac{\varphi\rbr{\theta - \theta'}}{q'\rbr{\theta'}}}\Bigg\vert_{\theta \in \partial\Theta} + \intop_{\Theta} \varphi\rbr{\theta - \theta'} g_1\rbr{\theta'}\, \frac{d\theta'}{2\pi}\;.
\end{equation}
More generally, one can check that the non-standard asymptotic behaviour of the ground-state energy takes the form of an expansion in odd powers of $R$, with the $R^{-1}$ term missing
\begin{equation}
    \tilde{E}\rbr{R} \underset{R\to\infty}{=} - Q R + \sum_{j=1}^\infty \frac{\Gamma_j}{R^{2j+1}}\;.
\label{eq:second_branch_asymptotics_full}
\end{equation}
We reiterate that there may exist as many distinct branches of the ground-state energy displaying an asymptotic of the type above as there exist subsets $\Theta$ solving \eqref{eq:small_q_eq}.

\subsubsection{An argument for the general square-root nature of the critical point}\label{sec:square_root_nature}

The previous arguments give us some solid ground to speculate that for $N>1$ the solution to the TBA has to be multi-valued and that there is a critical point at some positive value $R_{\rm c}>0$ of the radius below which there exists no real solution to the TBA equation. Numerics further show that this critical point is, at least for a choice of parameters, of square-root type, with the pseudo-energy $\varepsilon$ being a double-valued function of $R$. Here we present a simple argument based on the \emph{Lyapunov-Schmidt reduction}, a standard tool in the theory of non-linear systems, that supports this picture: for a generic choice of parameters $\theta_p$ and $N>1$, if the solution to the TBA equation is multi-valued, then it will have to present a \emph{fold} -- i.e. a square-root branching point -- at some value $R_{\rm c}>0$.

Let us rewrite the TBA equation \eqref{eq:TBA_eq} in the following form
\begin{equation}
    \mathcal{F}\sbr{\varepsilon\vert R} = 0\;,\qquad \mathcal{F}\sbr{\varepsilon\vert R} \doteq \varepsilon - R e + \sbr{\varphi\ast L\sbr{\varepsilon}}\;,
\end{equation}
and let us denote by $\rbr{\varepsilon_\ast\vert R_\ast}$ a solution point. Let us consider a small perturbation of the solution
\begin{equation}
    \mathcal{F}\sbr{\varepsilon_\ast + \delta\varepsilon\vert R_\ast} \sim \delta\varepsilon + \sbr{\varphi\ast\rbr{L'\sbr{\varepsilon_\ast} \delta\varepsilon}} = A_\ast \sbr{\delta\varepsilon}\;.
\end{equation}
The operator $A_\ast$ is the linearisation of $\mathcal{F}$. We are going to make the following reasonable hypotheses
\begin{itemize}
    \item The functional $\mathcal{F}$ is sufficiently differentiable in $\varepsilon$. For the purposes of this argument, a class $C^2$ is enough.
    \item $A_\ast$ is a \emph{Fredholm operator of index $0$}. In other words, $A_\ast$ and its adjoint $A_\ast^\dagger$ are bounded linear operators between Banach spaces with finite-dimensional kernels having the same dimension. The statement on the vanishing of the index can be recast to the requirement that operator $\sbr{\varphi \ast \rbr{L'\sbr{\varepsilon_\ast} \bullet}}$ is compact, which is always the case\footnote{One can, for example, verify this easily by checking that $\intop \abs{\varphi\rbr{\theta - \theta'}}^2 \abs{L'\sbr{\varepsilon_\ast}\rbr{\theta'}}^2 \, d\theta d\theta' < \infty$ and hence $\sbr{\varphi \ast \rbr{L'\sbr{\varepsilon_\ast} \bullet}}$ is a \emph{Hilbert-Schmidt operator}, which makes it automatically compact.} for $R_\ast>0$ and $N<\infty$.
    \item The kernels of $A_\ast$ and $A_\ast^\dagger$ are both one-dimensional. This hypothesis is reasonably verified for a generic choice of parameters $\theta_p$: the requirement that several eigenvalues of $A_\ast$ (or $A_\ast^\dagger$) simultaneously equal $0$ is a higher-codimension condition. Any small perturbation of the parameters will generally lift the eigenvalue degeneracy.
\end{itemize}
Whenever $A_\ast$ is invertible, the implicit function theorem guarantees the existence of a neighbourhood of $R_\ast$ on which a smooth function $\varepsilon\rbr{R}$ exists. Suppose however that at $\rbr{\varepsilon_\ast\vert R_\ast}$, the operator $A_\ast$ is singular which, by our assumptions, means that
\begin{equation}
    {\rm ker}A_\ast = {\rm span}\cbr{v}\;,\qquad {\rm ker}A_\ast^\dagger = {\rm span}\cbr{w}\;.
\end{equation}
Concretely, $v$ and $w$ are solutions to the homogeneous linear equations
\begin{equation}
    v\rbr{\theta} = \intop_{\mathbb{R}} \varphi\rbr{\theta - \theta'} \frac{v\rbr{\theta'}}{1 + e^{\varepsilon_\ast\rbr{\theta'}}}\,\frac{d\theta'}{2\pi}\;,\qquad w\rbr{\theta} = \frac{1}{1 + e^{\varepsilon_\ast\rbr{\theta}}} \intop_{\mathbb{R}} \varphi\rbr{\theta - \theta'}  w\rbr{\theta'}\,\frac{d\theta'}{2\pi}\;.
\end{equation}
Let us assume that this critical point is reached from large $R$ on the branch on which $\varepsilon\sim R \,e$ and that no other critical point is met before it. Then, since at large $R$ the operator $-\sbr{\varphi\ast\rbr{L'\sbr{\varepsilon}\bullet}}$ is ``small'', the eigenvalue becoming $1$ at the critical point $\rbr{\varepsilon_\ast\vert R_\ast}$ will be that of largest magnitude. Under this assumption, $v\rbr{\theta}$ and $w\rbr{\theta}$ can be chosen to be positive everywhere on the real line
\begin{equation}
    v\rbr{\theta}>0\;,\; w\rbr{\theta}>0\;,\quad \forall \theta\in\mathbb{R}\;,
\end{equation}
a fact that can be proven using the compactness and self-adjointness of the symmetrization of the operator $\sbr{\varphi\ast\rbr{L'\sbr{\varepsilon_\ast}\bullet}}$ and an integral-operator version of the Perron–Frobenius theorem.

Now, let us decompose a generic perturbation of $\varepsilon_\ast$ into its critical and complementary parts
\begin{equation}
    \delta\varepsilon\rbr{\theta} = x v\rbr{\theta} + y\rbr{\theta}\;,\qquad y\rbr{\theta}\quad{\rm s.t.}\quad\intop_{\mathbb{R}} w\rbr{\theta}^\ast y\rbr{\theta} \, d\theta = 0\;,
\end{equation}
take the perturbed equation
\begin{equation}
    \mathcal{F}\sbr{\varepsilon_\ast + x v + y\vert R_\ast + \delta R} = 0\;,
\end{equation}
choose a projector ${\rm P}$ onto the range of $A_\ast$, and consider the equation
\begin{equation}
    {\rm P}\mathcal{F}\sbr{\varepsilon_\ast + x v + y\vert R_\ast + \delta R} = 0\;.
\end{equation}
Thanks to the projection, we can use the implicit function theorem to state that a unique function $y\rbr{x,\delta R}$ exists in the vicinity of $x=\delta R=0$, that solves the above equation and such that $y\rbr{0,0} = 0$. This function, additionally, has vanishing $x$-derivative at $x=\delta R=0$:
\begin{equation}
    \frac{\partial}{\partial x} y\rbr{x,0}\vert_{x=0} = 0 \quad \Longrightarrow \quad y\rbr{x,\delta R} = y_{01} \delta R + y_{20} x^2 + \cdots \;,
\end{equation}
which can be verified by differentiating the range equation with respect to $x$ and using that $A_\ast v = 0$.

If we now consider the projection of the perturbed equation onto the complement of the range of $A_\ast$, i.e. on the kernel of the adjoint operator, we arrive at a \emph{scalar equation}
\begin{equation}
    W\rbr{x,\delta R} \doteq \intop_{\mathbb{R}} w\rbr{\theta}^{\ast} \mathcal{F}\sbr{\varepsilon_\ast + x v + y\rbr{x,\delta R}\vert R_\ast + \delta R}\rbr{\theta}\,d\theta = 0\;.
\end{equation}
Just as it happens for $y\rbr{x,\delta R}$, the function $W\rbr{x,\delta R}$ and its first $x$-derivative vanish at $x=\delta R=0$
\begin{equation}
    W\rbr{0,0} = \frac{\partial}{\partial x} W\rbr{x,0}\vert_{x=0} = 0\;.
\end{equation}
On the other hand, since $\partial_R \mathcal{F}\sbr{\epsilon\vert R} = - e$, with the $R$-derivative taken at fixed $\varepsilon$, we find that
\begin{equation}
    \frac{\partial}{\partial \delta R} W\rbr{0,\delta R}\vert_{\delta R = 0} = \intop_{\mathbb{R}} w\rbr{\theta}^{\ast} \sbr{-e\rbr{\theta} + A_\ast\sbr{\frac{\partial}{\partial \delta R}y\rbr{0,\delta R}\vert_{\delta R=0}}\rbr{\theta}} \, d\theta\;,
\end{equation}
and, since the second term in the square brackets lie in the range of $A_\ast$, we find
\begin{equation}
    \frac{\partial}{\partial \delta R} W\rbr{0,\delta R}\vert_{\delta R = 0} = - \intop_{\mathbb{R}} w\rbr{\theta}^{\ast} e\rbr{\theta} \, d\theta\;.
\end{equation}
Similarly, we can compute the second $x$-derivative of $W$ at the point $x=\delta R = 0$, which turns out to be
\begin{equation}
    \frac{\partial^2}{\partial x^2} W\rbr{x,0}\vert_{x=0} = \intop_{\mathbb{R}} w\rbr{\theta}^\ast \sbr{\varphi \ast \rbr{L''\sbr{\varepsilon_\ast} v^2}}\rbr{\theta}\,d\theta 
\end{equation}
Thus we have found that
\begin{equation}
    W\rbr{x,\delta R} = - a \delta R + b x^2 + O\rbr{\delta R^2} + O\rbr{x\delta R} + O\rbr{x^3} = 0\;,
\end{equation}
where
\begin{equation}
    \begin{split}
        a & = \intop_{\mathbb{R}} w\rbr{\theta}^\ast e\rbr{\theta}\,d\theta \;,\\
        b & = \frac{1}{2} \intop_{\mathbb{R}} w\rbr{\theta}^\ast \sbr{\varphi \ast \rbr{L''\sbr{\varepsilon_\ast} v^2}}\rbr{\theta}\,d\theta = \frac{1}{2} \iintop_{\mathbb{R}^2} w\rbr{\theta}^\ast \varphi\rbr{\theta - \theta'} \frac{e^{\varepsilon_\ast\rbr{\theta'}} v\rbr{\theta'}^2}{\rbr{1 + e^{\varepsilon_\ast\rbr{\theta'}}}^2} \, \frac{d\theta d\theta'}{2\pi}\;.
    \end{split}
\end{equation}
Since both $v$ and $w$ are positive everywhere, we conclude that $a>0$ and $b>0$. Finally we can write an approximate expression of a solution to the TBA equation in the vicinity of a critical point $\rbr{\varepsilon_\ast\vert R_\ast}\equiv \rbr{\varepsilon_{\rm c}\vert R_{\rm c}}$:
\begin{equation}
    x^2 \underset{R\sim R_{\rm c}}{\sim} \frac{a}{b} \delta R \qquad \Longrightarrow \qquad \varepsilon \underset{R\sim R_{\rm c}}{=} \varepsilon_{\rm c} \pm \sqrt{\frac{a}{b}} \sqrt{R - R_{\rm c}} \,v + O\rbr{R - R_{\rm c}}\;.
\end{equation}
Such a behaviour of the pseudo-energy translates into a similar square-root behaviour for the ground-state energy
\begin{equation}
    E\rbr{R} \underset{R\sim R_{\rm c}}{=} E_{\rm c} \pm \nu \sqrt{\frac{a}{b}} \sqrt{R - R_{\rm c}} + O\rbr{R - R_{\rm c}}\;,\qquad \nu \doteq \intop_{\mathbb{R}} e\rbr{\theta} \frac{v\rbr{\theta}}{1 + e^{\varepsilon_{\rm c}\rbr{\theta}}}\,\frac{d\theta}{2\pi}>0\;.
\label{square-root-near-fold}
\end{equation}
We remark that the inequalities $a>0$, $b>0$ and $\nu>0$ are strict, meaning that this square-root behaviour is structurally stable and no generic choice of parameters $\theta_p$ can alter it.

What this argument shows is that, for a generic choice of the parameters $\theta_p$ and for $N>1$, if a critical point exists and if this is the first one encountered when moving form large $R$ along the branch with asymptotic $\varepsilon \sim R\, e$ (which we know always exists), then this critical point must be of square-root type. What it does not prove is the existence and uniqueness of such critical point. Establishing this fact requires a more refined approach that we defer to a future publication.

\section{The \texorpdfstring{$2$CDD}{2CDD} model}\label{sec:2CDD_model}

\begin{figure}[t]
    \centering
    \includegraphics[width=0.7\linewidth]{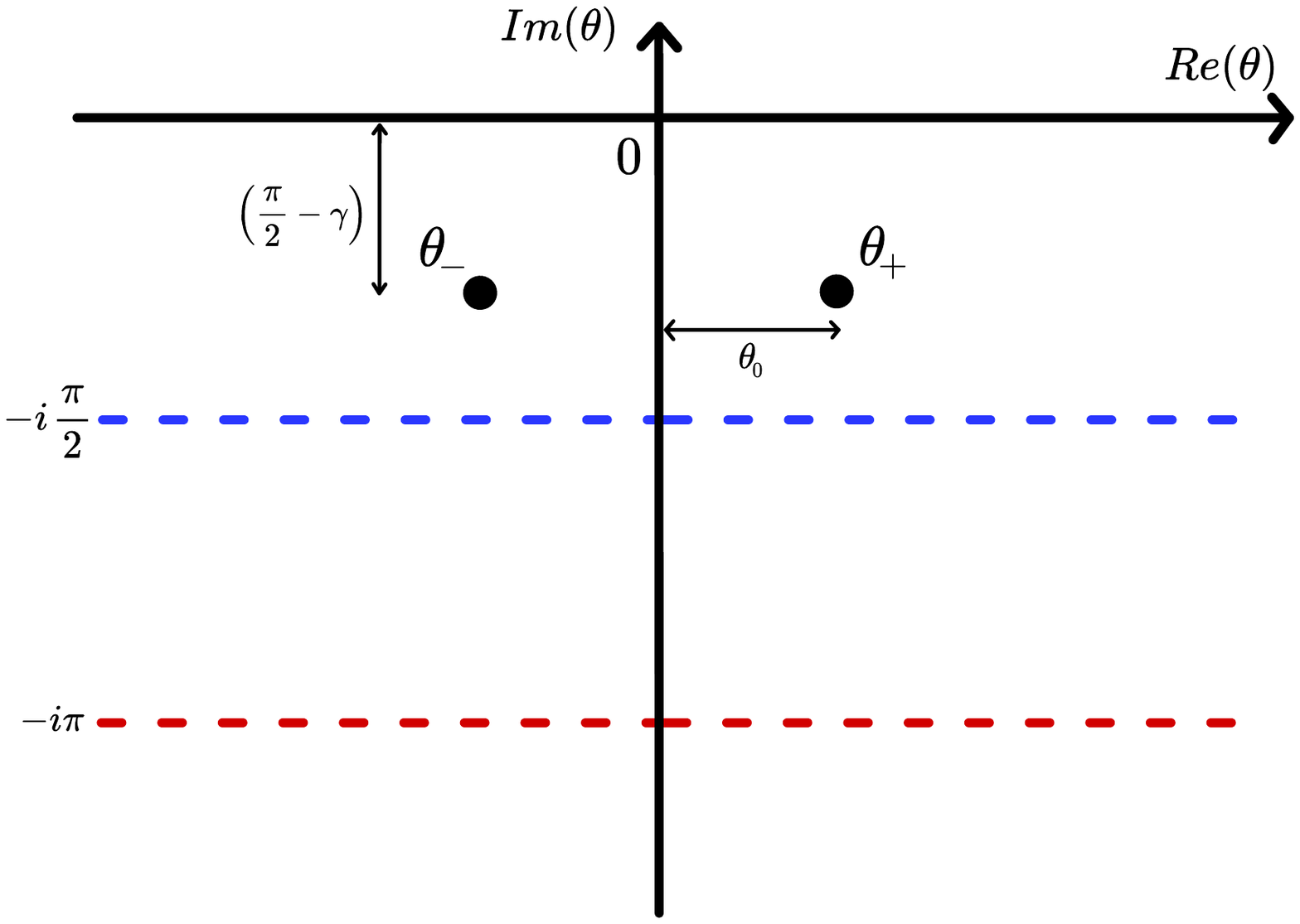}
    \caption{Configuration of the resonance poles in the $2$CDD model.}
    \label{ResonancePoles$2$CDDmodel}
\end{figure}

Hereafter, we will specialise our considerations and numerical analyses to one of the simplest non-trivial models of the $N$CDD family \eqref{eq:$N$CDD_S_matrix}, corresponding to the choice $N=2$. Depending on the ranges of the parameters $\ta_+$, $\ta_-$ we can identify $4$ distinct pole configurations \cite{Camilo:2021gro}, in agreement with the formula \eqref{eq:number_of_models} for the number of CDD models. In our applications we will devote our attention to one of them\footnote{This corresponds to the case (d) in \cite{Camilo:2021gro}}:
\begin{equation}
    S_{\rm 2CDD}(\ta)= - \frac{\sinh{\ta_+}+ \sinh{\ta}}{\sinh{\ta_+} - \sinh{\ta}} \frac{\sinh{\ta_-}+ \sinh{\ta}}{\sinh{\ta_-} - \sinh{\ta}} \;,\qquad \theta_{\pm}=\pm \theta_0 + \ri \left( \gamma - \pi/2 \right) \;,
\label{$2$CDDSmatrix}
\end{equation}
where $\theta_0 \in \mathbb{R}$ and $\gamma \in (-\pi/2 , \pi/2)$. These coordinates give the position of the two poles on the rapidity plane: by real analyticity $\ta_+= - \ta_-^*$, i.e. the poles are symmetric about the imaginary axis and, since $\gamma - \pi/2\in\rbr{-\pi,0}$, both lie in the lower half-plane, at a distance $\ta_0$ from the vertical axis. This parametrization also clarifies what happens near the ``boundary'' of the allowed values of the parameter in the so-called \emph{narrow-resonance limit} \cite{Camilo:2021gro}
\begin{equation}
    \gamma \to {\frac{\pi}{2}}^- \qquad \Longrightarrow \qquad \rm{Im}(\ta_{\pm}) \to 0^-\;,
\label{NarrowResLimit1}
\end{equation}
in which the two poles approach the real axis. In the strict limit, the position of the poles on the real axis violates the macro-causality condition unless one takes contextually the limit $\ta_0\to0$, in which case the model degenerates to a massive free fermion. See Fig.~\ref{ResonancePoles$2$CDDmodel} for an illustration of poles configuration for the $2$CDD model's S-matrix \eqref{$2$CDDSmatrix}. As already mentioned, different configurations of the poles are allowed for an $N$CDD model with $N=2$, however here we will focus only on this one and with a slight abuse of terminology, we will refer to it simply as \emph{the $2$CDD  model}. 
The TBA kernel
\begin{equation}
    \varphi_{\rm 2CDD}(\ta) = \sum_{\sigma, \sigma'= \pm 1} \frac{1}{\cosh{\left( \ta+ \sigma \ta_0 + i \sigma' \gamma \right)}}\,,
\label{2CDDkernel}
\end{equation}
is invariant under $\gamma \to -\gamma$ and $\theta_0 \to -\theta_0$ and therefore in our numerical explorations we will restrict to the positive quadrant of the parameter plane: $\ta_0 \geq 0$, $0 \leq \gamma < \pi/2$.

Here we will present some qualitative results about the general behaviour of the model and assemble a more detailed report in Appendix \ref{Numerics}.

\begin{figure}[t]
    \begin{center}
    \includegraphics[width=0.7\linewidth,page=1]{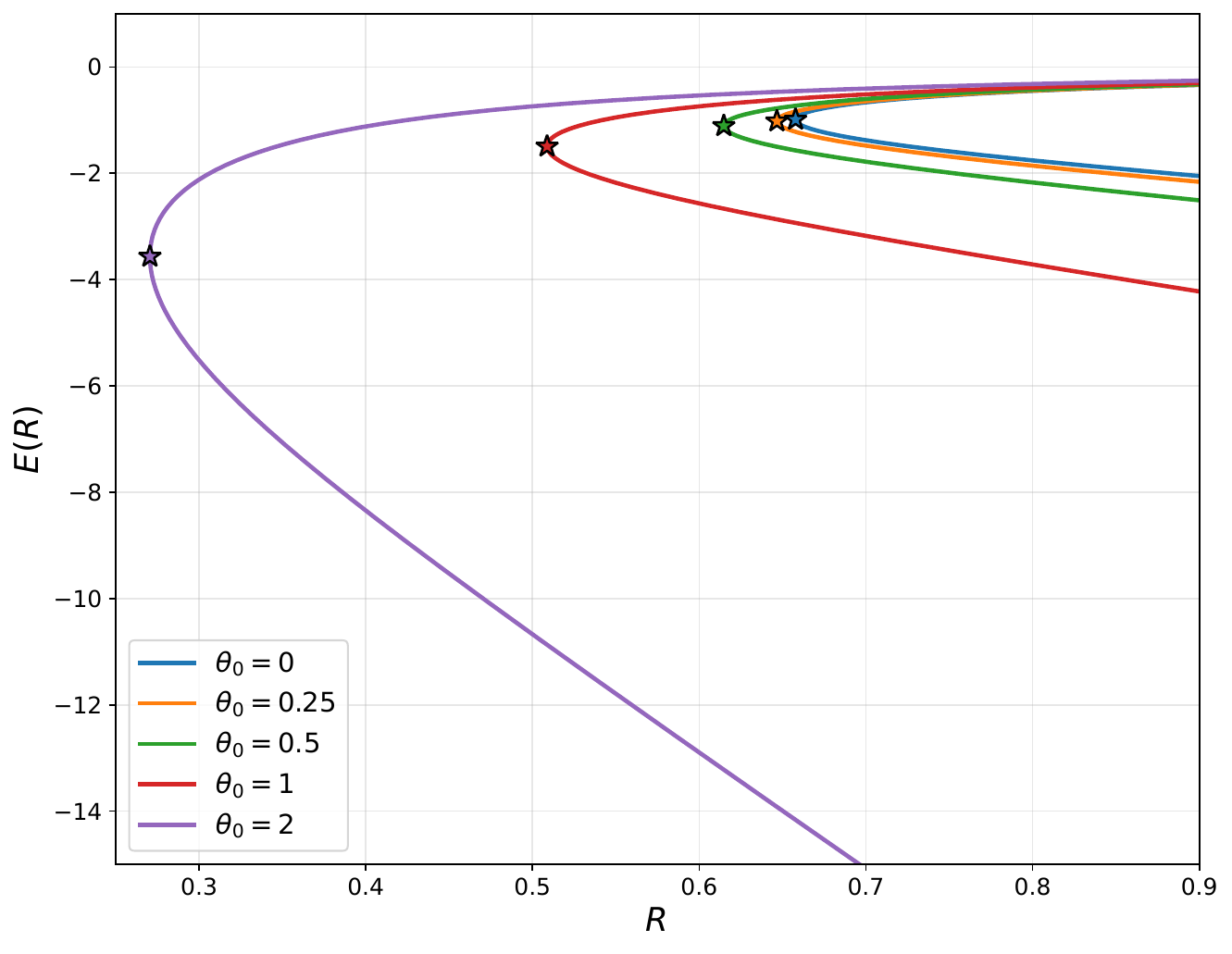}
    \caption{Ground-state energy behaviour for increasing values of $\theta_0$ and fixed $\gamma=3 \pi/20$. The value of $\gamma$ is kept equal to that of the reference benchmark, so that the change in the branch geometry is entirely due to the change in $\theta_0$. As $\ta_0$ increases the fold is strongly compressed towards the $R=0$ axis, while the magnitude of the post-fold energy and of the large-$R$ slope increases. This illustrates the strong dependence of the Hagedorn fold on $\theta_0$ (away from the narrow resonance limit). }
    \label{$2$CDD-bigtheta0}
    \end{center}  
\end{figure}

As discussed in the previous sections, the main feature of interest of this model is the folding of its free-energy curve at a point $R = R_{\rm c} > 0$ that we call inverse Hagedorn temperature, and a consequent non-standard IR behaviour 
\eqref{eq:second_branch_asymptotics_full} on the second branch of the curve. The natural observables for the numerical exploration of the parameter space are the following quantities:
\begin{itemize}
    \item the coordinates of the branch point on the $\rbr{R,E}$ plane, i.e. the inverse Hagedorn temperature $R_{\rm c}\rbr{\ta_0,\gamma}$ and the ground-state energy at the Hagedorn point $E_{\rm c}\rbr{\ta_0,\gamma}$;
    \item the coefficient $Q\rbr{\ta_0,\gamma}$ of the linear second-branch behaviour of the ground-state energy \eqref{eq:second_branch_asymptotics};
    \item the coefficient $\Gamma_1\rbr{\ta_0,\gamma}$ of the first subleading correction to the linear second-branch behaviour of the ground-state energy (see \eqref{eq:second_branch_asymptotics}-\eqref{eq:second_branch_asymptotics_full}).
\end{itemize}
The numerics gives us a very simple and robust trend. As already observed in \cite{Camilo:2021gro} the strongest dependence is in the $\ta_0$ variable. At fixed $\gamma$, increasing $\theta_0$ moves the fold towards smaller $R$, makes the fold energy more negative, and increases the magnitude of the asymptotic slope:
\begin{equation}
    \theta_0 \rightarrow + \infty \quad \Longrightarrow \quad R_c\rightarrow 0^+\;, \quad E_c\rightarrow \textrm{more negative} \;, \quad Q\rightarrow + \infty \;.
\label{$2$CDD-Scan-Qualitative-1}
\end{equation}
At large $\theta_0$, the fold is compressed close to $R=0$, while the post-fold energy becomes very steep, see Figure \ref{$2$CDD-bigtheta0}. This behaviour is reasonable since we expect the $2$CDD model to approach a massive free fermion in the $\ta_0\to\infty$ limit
\begin{equation}
    S_{\rm 2CDD}(\ta) \underset{\ta_0\to\infty}{\sim} -1 - 8 \ri e^{-\ta_0}\sinh\theta \cos\gamma + 32 e^{-2\theta_0} \sinh^2\theta \cos^2\gamma + O\rbr{e^{-3\theta_0}}\;.
\end{equation}
Note that in this limit the TBA kernel \eqref{2CDDkernel} takes the form of a generalised $\TTb$ deformation of the free fermionic one 
\begin{equation}
    \varphi_{2{\rm CDD}}\rbr{\theta} \underset{\theta_0\to\infty}{\sim} 8\sum_{n=0}^{\infty} \rbr{-1}^n e^{-\rbr{2n+1}\theta_0} \cos\rbr{\rbr{2n+1}\gamma} \cosh\rbr{\rbr{2n+1}\theta}\;.
\end{equation}

\begin{figure}[tb]
    \centering
    \includegraphics[width=0.45\linewidth]{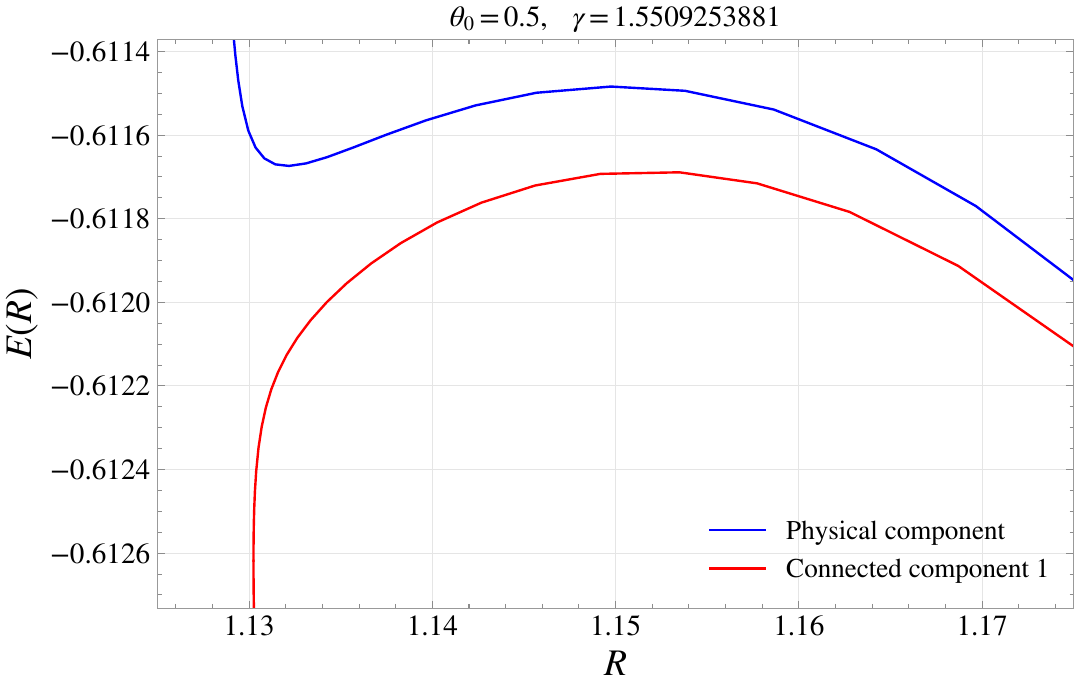}
    \includegraphics[width=0.45\linewidth]{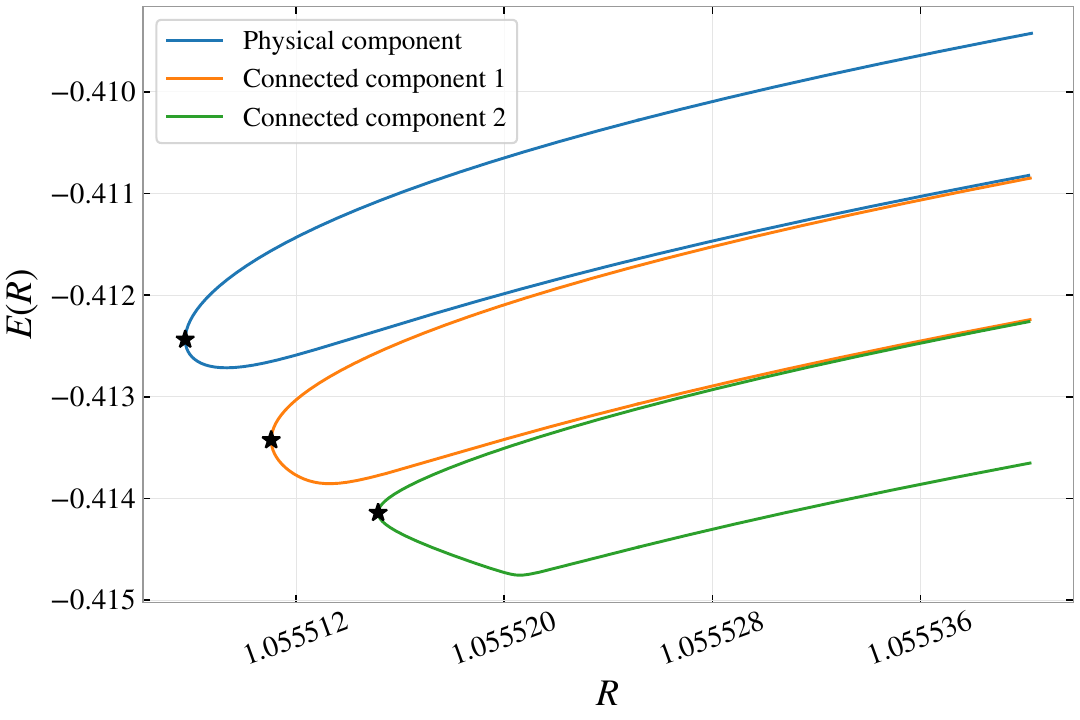}
    \caption{Nearby solution components close to the narrow-resonance boundary. The physical component (in blue) seems to be ``affected" by other components. In the left picture, with $\ta_0=0.5$ and $\gamma \simeq 1.5509$, we zoom in the bump near the fold: the post-fold segments turn upwards and approach branches of neighbouring components. On the right, with $\ta_0=0.5$ and $\gamma \simeq 1.5707$, the physical component is approached by two additional resolved components. Stars mark the minimum-$R$ folds. This local view resolves the rising portions associated with the bumps, but does not include their subsequent maxima. Further numerical details are reported in Appendix~\ref{Numerics}, Subsection~\ref{sec:2cdd-narrow-resonance}. }
    \label{PALC-narrow-res-lim}
\end{figure}

Fixing $\theta_0$ and increasing $\gamma$, on the other hand, produces the opposite behaviour
\begin{equation}
    \gamma\rightarrow \pi/2 \quad \Longrightarrow \quad R_c\rightarrow  \textrm{larger values} \;, \quad E_c \rightarrow 0^-\;, \quad Q\rightarrow 0^+ \;.
\label{$2$CDD-Scan-Qualitative-2}
\end{equation}
These trends hold throughout the regular part of the sampled parameter space and become especially pronounced on approaching the narrow-resonance region \eqref{NarrowResLimit1}. As $\gamma$ gets closer to the boundary $\pi/2$ and the $S$-matrix poles approach the real axis, the fold becomes 
strongly compressed in the $(R,E)$ plane. The corresponding PALC trajectories develop a bump on its post-fold branch: the ground-state energy initially decreases, rises again and then resumes its asymptotically linear decrease towards $-\infty$. Resolving the neighbouring components shows that the rising segment runs close to a branch of the next component, as illustrated in Fig.~\ref{PALC-narrow-res-lim}. This associates the deformation of the curve with the nearby solution structure.

Approaching the narrow-resonance boundary, the observed components draw progressively closer together. In particular, the separation in $R$ between all pairs of tracked folds decreases at every accepted parameter step. The strict limit, in which the resonance poles reach the real rapidity axis, lies outside the allowed parameter domain of the model at fixed nonzero $\ta_0$: the poles must remain below the real axis in order to ensure that no new bound-state poles are introduced.
Numerical details are given in Appendix~\ref{sec:2cdd-narrow-resonance}.

Apart from the narrow-resonance limit, there exist another delicate point in the parameter space of this model at which the two poles coincide on the negative imaginary axis $\theta_{\pm} \to - \ri \pi/2$. We call this the \emph{coincident-pole limit}
\begin{equation}
    \gamma \to 0 \,,\qquad \theta_0 \to 0\;.
\label{$2$CDD-coincidentpole-limit1}
\end{equation}
Though in this limit all the numerical observables remain finite, the numerical extraction of the subleading coefficients becomes increasingly delicate. We remark that, in the case of the $N=1$ CDD model with a pole at $\theta = \ri \rbr{\gamma - \pi/2}$, that is the sinh-Gordon model, the limit $\gamma\to0$ corresponds to the \emph{self-dual point}\footnote{We are not claiming the existence of a duality in the case of the $2$CDD model. However, in this limit the S-matrix of the $2$CDD model is identical -- up to a minus sign -- to the square of the sinh-Gordon model's S-matrix at the self-dual point.} and is known to present related numerical subtleties that are still under study to this day \cite{Konik_2021}.

Finally, unlike the other numerical observables we already discussed that exhibit rather simple trends, the first subleading coefficient $\Gamma_1(\ta_0, \gamma)$ possesses a richer structure. In particular, it does not have a fixed sign (see Appendix \ref{Numerics}) and we can identify the continuous, codimension-one zero-locus 
\begin{equation}
    \mathcal Z_{\Gamma_1} = \left\{ (\theta_0,\gamma): \Gamma_1(\theta_0, \gamma)=0 \right\}\;,
\label{Gamma1-zero-locus1}
\end{equation}
in the two-dimensional $2$CDD model parameter space. Provided
$\partial_\gamma \Gamma_1\neq0$,
this locus can locally be parametrised as
$\gamma=\Gamma_0^{\rm fit}(\theta_0)$ (the numerical analysis shows this curve is not monotonic). On the zero locus, the post-fold expansion \eqref{eq:second_branch_asymptotics_full} no longer contains the $R^{-3}$ correction
\begin{equation}
    \tilde{E}(R) = -Q R + \frac{\Gamma_2}{R^5} + O(R^{-7}) .
\end{equation}
As we are going to see later, this change in the subleading correction to the linear term will produce a rather important change in the $\TTb$ deformation of the $2$CDD model.

\begin{figure}[tb]
\centering
\includegraphics[width=0.75\linewidth]{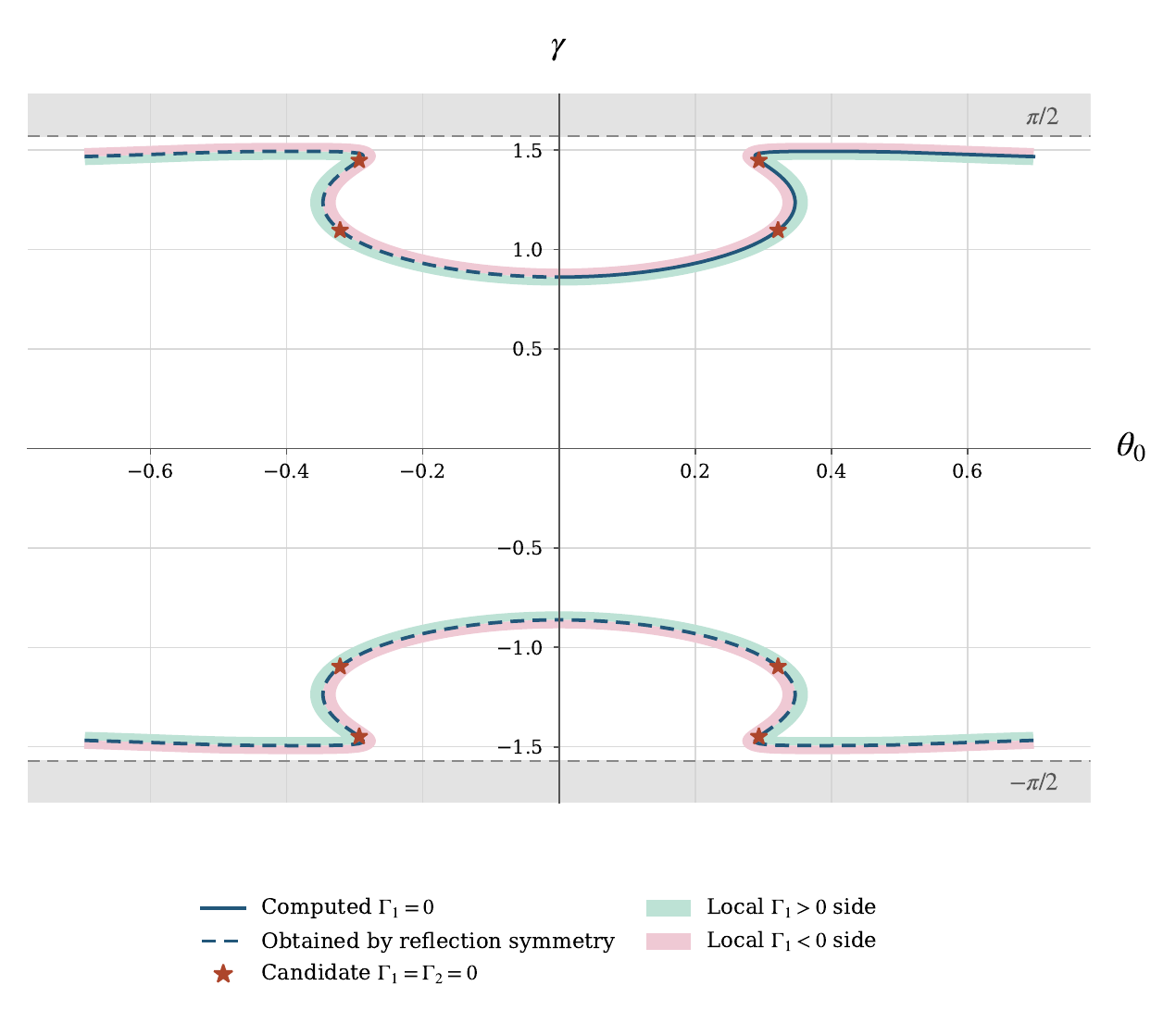}
\caption{Explored numerical locus $\Gamma_1=0$ in the $2$CDD parameter plane. The solid curve is computed by outer PALC to $\ta_0=0$; dashed curves follow by reflection symmetry. Green and pink bands indicate the local $\Gamma_1>0$ and $\Gamma_1<0$ sides, with schematic widths. Grey shading marks $|\gamma|\geq\pi/2$. Stars denote unconfirmed candidates for $\Gamma_1=\Gamma_2=0$. Numerical details are given in Appendix~\ref{subleadingApp}.}
\label{fig:2cdd-zero-locus}
\end{figure}

\section{The \texorpdfstring{$\TTb$}{TTbar} deformation}
\label{Section3}

Here we very briefly review the effects of a $\TTb$ deformation on the ground-state energy of a factorised scattering theory. We refer the reader to standard literature for details \cite{Smirnov:2016lqw, Cavaglia:2016oda}.

\begin{figure}[ht]
    \centering
    \includegraphics[width=0.8\linewidth]{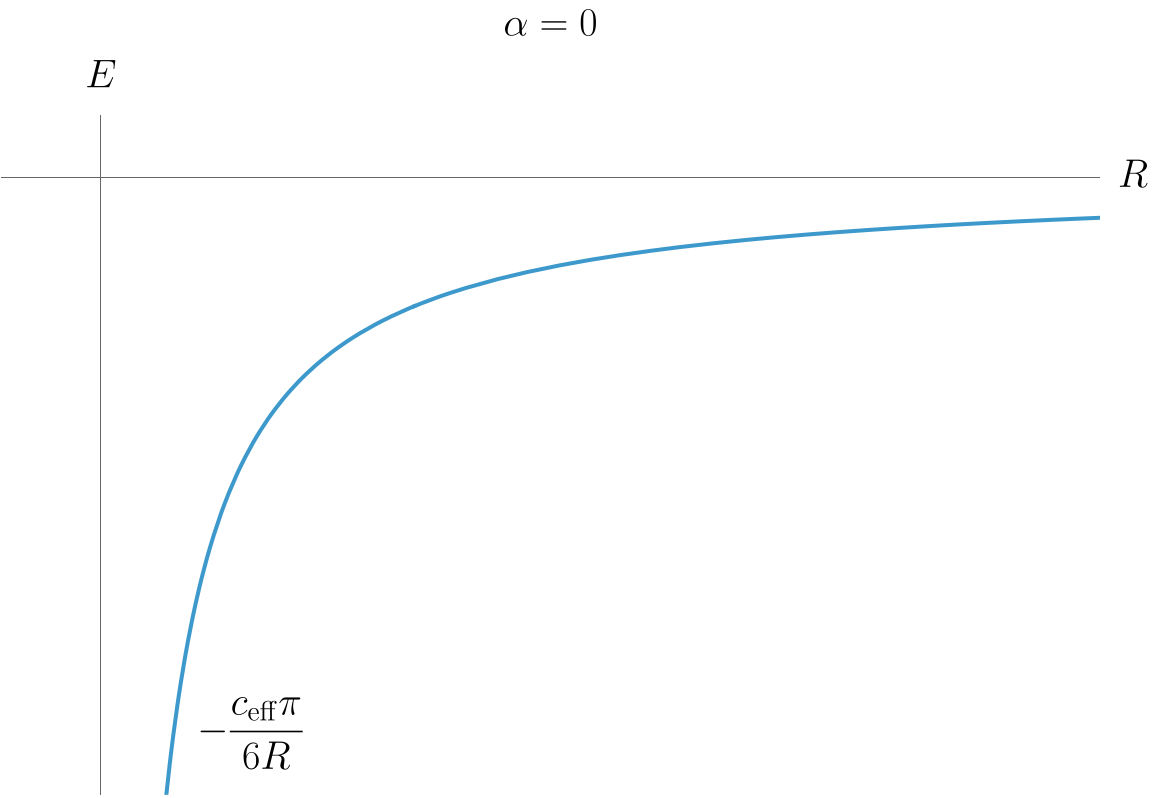}
    \caption{Common qualitative shape of the ground-state energy $E\rbr{R}$ for a UV complete factorised scattering theory. The characteristic feature is the $1/R$ behaviour as $R\to0^+$ which signals the presence of a CFT fixed point with central charge $c_{\rm eff}$ in the UV. }
    \label{fig:undef_gs_UVc_energy}
\end{figure}

\begin{figure}[ht]
    \begin{subfigure}{.49\textwidth}
        \centering
        \includegraphics[width=.9\linewidth]{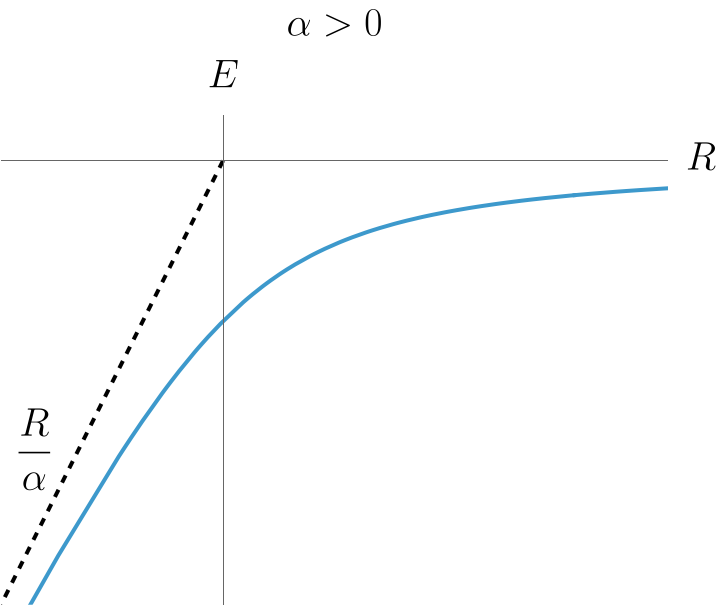}
    \end{subfigure}
    \begin{subfigure}{.49\textwidth}
        \centering
        \includegraphics[width=.9\linewidth]{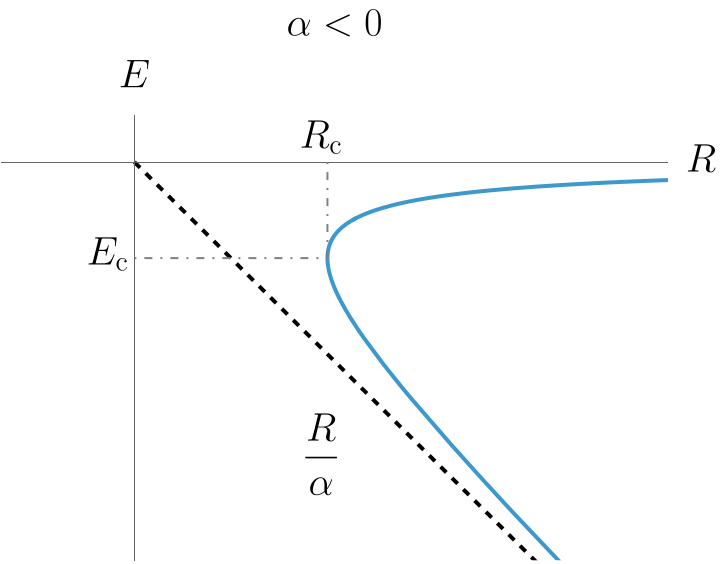}
    \end{subfigure}
    \caption{Qualitative depiction of the effects of a $\TTb$ deformation on the ground-state energy of a UV complete theory. Notice the stark difference between the $\alpha>0$ and $\alpha<0$ cases.}
    \label{fig:def_gs_UVc_energy}
\end{figure}

Consider a relativistic factorised scattering theory involving a single neutral particle\footnote{For the purposes of this work, it is sufficient to review this simple setup. The effect of a $\TTb$ deformation on more complicated theories can be derived along similar lines to the ones presented here.} with a scattering amplitude $S\rbr{\theta}$ of fermionic type $S\rbr{0} = -1$. At the level of the scattering, a $\TTb$ deformation is implemented by the dressing of the theory's scattering amplitudes by a specific exponential CDD factor
\begin{equation}
    S\rbr{\theta} \quad \longmapsto \quad S_\alpha\rbr{\theta} \doteq S\rbr{\theta} e^{-\ri \alpha M^2 \sinh\theta}\;,
\label{eq:S_matrix_TTb_deformed}
\end{equation}
where we extracted a squared mass factor from the deformation coefficient, leaving it dimensionful $\sbr{\alpha} = {\sf M}^{-2}$.
%
At the level of the TBA equation, such a dressing of the $S$ matrix produces an additive deformation of the kernel $\varphi$
\begin{equation}
    \varphi\rbr{\theta}\quad \longmapsto \quad \varphi_\alpha\rbr{\theta} \doteq \varphi\rbr{\theta} - \alpha M^2 \cosh\theta = \varphi\rbr{\theta} - \alpha M e\rbr{\theta}\;.
\end{equation}
One important fact is that $M e\rbr{\theta-\theta'} = e\rbr{\theta} e\rbr{\theta'} - p\rbr{\theta}p\rbr{\theta'}$, which follows from the sum-to-product formulas of hyperbolic functions. Then the TBA equation for the perturbed theory becomes
\begin{equation}
    \varepsilon_\alpha = R\, e - \sbr{\varphi_\alpha \ast L\sbr{\varepsilon_\alpha}} = \rbr{R - \alpha E_\alpha\rbr{R}} e - \sbr{\varphi \ast L\sbr{\varepsilon_\alpha}}\;,
\label{eq:R_shift_TBA}
\end{equation}
where we used that $E_\alpha\rbr{R} = -\intop_{\mathbb{R}} e\rbr{\theta} L\sbr{\varepsilon_\alpha}\rbr{\theta}\,d\theta/(2\pi)$ and that the pseudo-energy for the ground-state is an even function of $\theta$. What the equation \eqref{eq:R_shift_TBA} implies is that the net effect of a $\TTb$ deformation is a ground-state-energy-dependent shift of the cylinder radius. Writing $\varepsilon\rbr{\theta\vert R}$ for the undeformed pseudo-energy, one has
\begin{equation}
    \varepsilon_\alpha\rbr{\theta\vert R} = \varepsilon\rbr{\theta\vert R - \alpha E_\alpha\rbr{R}}\quad \Longrightarrow \quad E_\alpha\rbr{R} = E\rbr{R - \alpha E_\alpha\rbr{R}}\;.
\label{eq:TTbar_R_shift}
\end{equation}
This shift can be equivalently restated by saying that a $\TTb$ deformation performs an \emph{affine transformation} $\rbr{R,E}\to \rbr{R + \alpha E,E}$ on the $\rbr{R,E}$ plane. Assuming that the undeformed theory is UV complete, its ground-state energy will qualitatively be of the form in Figure \ref{fig:undef_gs_UVc_energy}.
Under the specific affine transformation $\rbr{R,E}\to \rbr{R + \alpha E,E}$, the ground-state energy graph of a UV complete theory will be modified in one of the two ways depicted in Figure \ref{fig:def_gs_UVc_energy}. Depending on the sign of the deformation parameter $\alpha$ one can either have
\begin{itemize}
    \item $\alpha>0$\\ a ground-state energy approaching a constant value $\kappa_\alpha \doteq - E_\alpha\rbr{0}$ at $R=0$, which solves the equation
    \begin{equation}
        \kappa_\alpha = - E\rbr{\alpha \kappa_\alpha}\;,\qquad \kappa_\alpha >0\;.
    \end{equation}
    \item $\alpha<0$\\ the appearance of a square-root branching point at $R_{\rm c}>0$, with the critical radius determined by the equation
    \begin{equation}
        E'\rbr{R_{\rm c} - \alpha E_\alpha\rbr{R_{\rm c}}} = - \frac{1}{\alpha}\;.
    \end{equation}
\end{itemize}
For small values of $\abs{\alpha}$ it is possible to use the Casimir behaviour of $E\rbr{R}\sim -\frac{\pi c_{\rm eff}}{6R}$ to determine the approximate expressions
\begin{equation}
    \kappa_\alpha \underset{\alpha\to 0^+}{\sim} \sqrt{\frac{\pi c_{\rm eff}}{6\alpha}}\;,\qquad \rbr{R_{\rm c},E_\alpha\rbr{R_{\rm c}}} \underset{\alpha\to0^-}{\sim} \rbr{\sqrt{\frac{2\pi c_{\rm eff}}{3}\abs{\alpha}},- \sqrt{\frac{\pi c_{\rm eff}}{6\abs{\alpha}}}}\;.
\end{equation}
Corrections to these universal forms will inevitably depend on the specific details of the undeformed theory.
One common feature of the two cases is the large $-R/\alpha$ behaviour of $E_\alpha\rbr{R}$ at fixed $\alpha$. In both cases one can check that
{{\begin{equation}
    E_\alpha\rbr{R} \underset{R/\alpha\to-\infty}{\sim} \frac{R}{\alpha} + \frac{c_{\rm eff}\pi}{6 R} + \cdots\;,
\end{equation}}}
where for $\alpha<0$ this behaviour describes the lower branch.

It is important to stress that the above discussion concerns only
the ground-state energy. The reality of the vacuum branch does not
necessarily imply that the full finite-volume spectrum remains real
for the same sign of the deformation. Indeed, the universal
$\TTb$ spectral flow for an excited state with undeformed energy
$E_n^{(0)}(R)$ and momentum $P_n$ can be written, in our conventions,
as
\beq
E_{n,\alpha}(R)
=
\frac{R}{2\alpha}
\left[
1-
\sqrt{
1-\frac{4\alpha}{R}E_n^{(0)}(R)
+\frac{4\alpha^2}{R^2}[P_n(R)]^2
}
\right].
\label{eq:TTbar_excited_spectrum}
\eeq
For $\alpha>0$, the expression under the square root can become
negative for sufficiently energetic states, already in the
zero-momentum sector. Thus, while the vacuum energy can remain
perfectly real and approach a finite value as $R\to0^+$, the
corresponding excited-state spectrum may contain complex energies.
This is the sign associated with non-perturbative ambiguities in
the torus partition function, as discussed in
\cite{Jiang_2021,Aharony:2018bad} (see also \cite{Griguolo:2022hek,Griguolo:2022vdx}). Because of these properties, in the literature, this sign of the deformation is often dubbed as the \textit{wrong sign}.

It is quite remarkable, and will be important for our purposes, that the ground-state energy of an $N$CDD theory with $N>1$ and that of a UV complete theory deformed by $\TTb$ with $\alpha<0$ have the same qualitative behaviour, even though their scattering amplitude have wildly different analytic properties. In both cases the ground-state energy has a branching point at some finite value $R_{\rm c}>0$, is complex for $0<R<R_{\rm c}$ and has at least two branches for $R>R_{\rm c}$, a standard one with exponentially suppressed $R\to\infty$ asymptotic and a non-standard one, linearly diverging with $R$. The ``universal'' nature of the square-root branching point and of the linear behaviour of the non-standard branch are perhaps less surprising than they first appear. Apart from the mathematical justification presented in \S\ref{sec:square_root_nature}, we propose an intuitive argument. It is the structure of the TBA equation itself that dictates the $R\to\infty$ behaviour on the non-standard branch and the details of the kernel, equivalently of the scattering amplitude, only matter at the quantitative level\footnote{As shown in \cite{Camilo:2021gro}, the mathematical mechanism which gives rise to a non-standard asymptotic in a $\TTb$ deformed theory is different from the one at play in $N$CDD models that we described above. In the former case, $\varepsilon \to 0$ as $R\to\infty$ and the balance of the TBA equation at large $R$ is between the driving term $R \,e$ and the convolution $\sbr{\varphi\ast L\sbr{\varepsilon}}$ that diverges because the $\TTb$ kernel is not integrable on $\mathbb{R}$. This different mechanism notwithstanding, the resulting $R\to\infty$ behaviour of the ground-state energy is still linear in $R$.}. On the other hand, the square-root-type critical point is a \emph{fold}, the simplest type of elementary catastrophe, of type $A_2$ in the Arnol'd's ADE classification, requiring the tuning of a single control parameter. Any other type of critical point would require the tuning of additional parameters, making their existence non-generic. The question on the potential existence of non-fold critical points for finely-tuned S-matrices is indeed very interesting. However it is a rather hard one. In order to have a non-fold singularity, at least one of the assumptions in \S\ref{sec:square_root_nature} has to be violated. For example in the case in which the linearised operator $A_\ast$ has a kernel of rank higher than $1$, a singularity structure more complicated then just a fold may arise. Given the difficulty of addressing consistently such questions, we will postpone a careful analysis of these matters to future publications.

While the leading asymptotic behaviour on the non-standard branch is homologous in $N$CDD and $\TTb$-deformed theories, we should be careful when attempting to push this parallel further. First, as we have seen, the $N$CDD models generically present multiple distinct non-standard branches, while $\TTb$-deformed theories only possess one non-standard branch. There is however another subtle but important difference between the two cases. In a UV theory deformed by $\TTb$ with $\alpha<0$, the first correction to the linear behaviour is proportional to $1/R$ and constitute a sort of ``memory'' of the Casimir term of the non-deformed theory. On the other hand, in $N$CDD models with $N>1$, the non-standard asymptotic behaviour \eqref{eq:second_branch_asymptotics_full} is missing the $1/R$ term and the first correction is proportional to $1/R^3$. Additionally, as mentioned in \S\ref{sec:2CDD_model} there exist sub-manifolds in the parameter space of an $N$CDD model on which a number of coefficients $\Gamma_j$ vanish. Thus with a sufficient number of parameters at our disposal, we expect to be able to single out $S$-matrices leading to any of the following second-branch behaviours
\begin{equation}
    \tilde{E}_{\ell}\rbr{R} \underset{R\to\infty}{\sim} -Q R + \Gamma_{\ell} R^{-2\ell-1} + O\rbr{R^{-2\ell-3}}\;,\qquad \ell\in\mathbb{Z}_{\geq1}\;.
\label{eq:slower_scaling_function}
\end{equation}

\section{Restoring UV completion via \texorpdfstring{$\TTb$}{TTbar} perturbations}
\label{Section4}
\begin{figure}[ht]
    \begin{subfigure}{.49\textwidth}
        \centering
        \includegraphics[width=.9\linewidth]{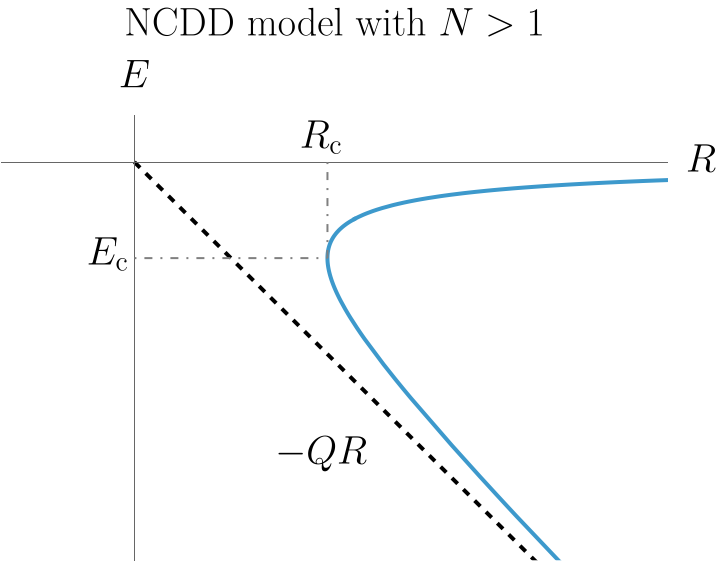}
    \end{subfigure}
    \begin{subfigure}{.49\textwidth}
        \centering
        \includegraphics[width=.9\linewidth]{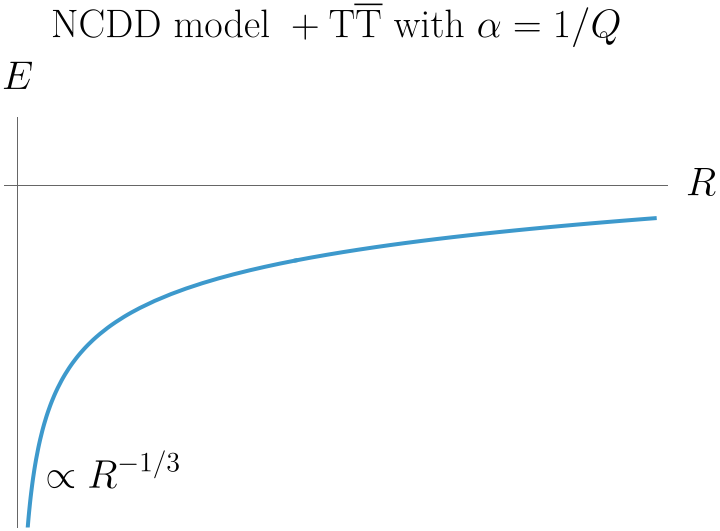}
    \end{subfigure}
    \caption{Qualitative depiction of the expected result of a $\TTb$ deformation on a $N$CDD model with $N>1$. Anticipating the discussion in the text, if one chooses $\alpha = 1/Q>0$, the affine transformation will bend the non-standard large-$R$ branch, effectively cancelling the leading linear displacement, so that the large $R$ secondary branch approaches the $R_{\alpha}=0$ axis. However, the residual $R\to0$ behaviour will not be a Casimir one.}
    \label{fig:$N$CDD_def_gs_energy}
\end{figure}

As we have just seen, the net effect of a $\TTb$ deformation -- at the level of the TBA -- is to perform an affine transformation of the $\rbr{R,E}$ plane. This fact is independent of the specific form of the undeformed ground-state energy $E\rbr{R}$, as is evident from the derivation of \eqref{eq:TTbar_R_shift}. The only assumption we made there was that the pseudo-energy is even in $\theta$, which is indeed true for all $N$CDD models\footnote{For $N>1$, where uniqueness of the solution to the TBA equation is not guaranteed, one may worry that $\varepsilon\rbr{-\theta}\neq\varepsilon\rbr{\theta}$, as the symmetry $\theta\to-\theta$ of the equation may map one solution to a different one. However it is easy to check that the solution of the TBA with standard large $R$ asymptotic \eqref{eq:standard_asymptotic} is an even function. Local continuation in $R$ of this branch cannot spoil this property and we thus conclude that the pseudo-energy continuously connected (in $R$) to the standard asymptotic is an even function of $\theta$.}. We can then ask what happens when we take the ground-state energy of an $N$CDD model with $N>1$ and deform it with $\TTb$, specifically with $\alpha>0$. Since, as we have seen, the pseudo-energy for these models is expected to have a second-branch, linear large $R$ behaviour \eqref{eq:second_branch_asymptotics}, the expectation is that an appropriate choice of $\alpha$ should bend the graph so as to remove the branching point. The situation is depicted qualitatively in Figure \ref{fig:$N$CDD_def_gs_energy}.

Let us see analytically what happens when we deform an $N$CDD model with second branch large $R$ behaviour \eqref{eq:second_branch_asymptotics} with $\TTb$. In full generality, we will have the following functional equation for the deformed ground-state energy
\begin{equation}
    E_\alpha\rbr{R} = E\rbr{R - \alpha E_\alpha\rbr{R}}\;.
\end{equation}
Let us suppose that the deformed ground-state energy diverges to negative values as $R\to0^+$. We will be general and will not ask for this divergence to be of Casimir type. Then, the argument of $E$ on the right-hand-side of the functional equation approaches $+\infty$ and we are allowed to use one of the large-$R$ behaviours of $E\rbr{R}$. Clearly the standard behaviour $\lim_{R\to\infty}E\rbr{R} = 0$ does not balance the equation, so let us choose the second branch asymptotic \eqref{eq:second_branch_asymptotics}
\begin{equation}
    E_\alpha\rbr{R} \underset{R\to0}{=} -Q \rbr{R - \alpha E_\alpha\rbr{R}} + \frac{\Gamma_1}{\rbr{R - \alpha E_\alpha\rbr{R}}^3} + O\rbr{\rbr{R - \alpha E_\alpha\rbr{R}}^{-5}}\;,
\label{eq:TTb_def_$N$CDD_free_energy_eq}
\end{equation}
where
\begin{equation}
    \Gamma_1 \doteq \frac{\pi}{6} \rbr{\frac{7\pi^2}{30} \frac{q''\rbr{\theta}}{q'\rbr{\theta}^3} - \frac{g_1\rbr{\theta}}{q'\rbr{\theta}}}\Bigg\vert_{\theta\in\partial\Theta}\;.
\end{equation}
 We immediately see that the required condition $E_\alpha\rbr{R}\to-\infty$ can only be verified if $\alpha = 1/Q$ and $\Gamma_1\geq0$. If this last condition is not satisfied, then it is impossible to balance \eqref{eq:TTb_def_$N$CDD_free_energy_eq} while asking $E_{\alpha}(R)\underset{R\to0}{\longrightarrow}-\infty$. Hence we restrict ourselves to the cases in which $\Gamma_1\geq0$ and the $\TTb$ coupling obeys the fine-tuning condition
\begin{equation}
    \alpha = \frac{1}{Q} \equiv \rbr{\intop_{\Theta} e\rbr{\theta} q\rbr{\theta}\,\frac{d\theta}{2\pi}}^{-1} > 0\;.
    \label{eq87}
\end{equation}
It is then not hard to verify that an equation of the type \eqref{eq:TTb_def_$N$CDD_free_energy_eq} implies the following small $R$ expansion for the deformed ground-state energy
\begin{equation}
    E_{1/Q}\rbr{R} \underset{R\to0}{=} - \rbr{\frac{Q^2 \Gamma_1}{R}}^{1/3} + \sum_{k=0}^\infty F_k R^{(2k+1)/3}\;.
    \label{Exotic-scaling-1/3}
\end{equation}

Thus while a tuned $\TTb$ deformation is indeed capable of removing the branching singularity of the $N$CDD models, the resulting theory is still not a standard UV complete theory\footnote{Remarkably, the critical tuning required to remove the ground-state branching point therefore selects precisely
the ``wrong-sign'' $\TTb$-deformation discussed above.}. The ``sub-Casimir'' $R^{-1/3}$ behaviour, arising as a direct consequence of the missing $1/R$ term in the large $R$ expansion of $E\rbr{R}$ in $N$CDD models, is very unusual. While still signalling the presence of infinitely many degrees of freedom, it implies a growth of the density of states slower than expected in a proper Wilsonian QFT. To see this explicitly, we can use a simple saddle point calculation to determine the leading growth of the density of states
\begin{equation}
    \begin{split}
        \rho\rbr{E} &~ \propto \intop e^{R E} \mathcal{Z}_{1/Q}\rbr{R}\,dR =  \intop e^{R E - L E_{1/Q}\rbr{R}}\,dR \sim \intop e^{R E + L \rbr{\frac{Q^2\Gamma_1}{R}}^{1/3}}\,dR  \\[.2cm]
        & \sim \exp\sbr{\frac{4}{3^{3/4}} \rbr{L^3 Q^2\Gamma_1 E}^{1/4}}\;.
    \end{split}
\end{equation}

We stress that the special sub-Cardy growth
\begin{equation}
    E_{1/Q}\rbr{R} \underset{R\to0}{\propto} R^{-1/3} \quad \Longrightarrow \quad \log\rho\rbr{E} \underset{E\to\infty}{\propto} E^{1/4}\;,
    \label{88}
\end{equation}
that we derived is the \emph{generic behaviour of a fine-tuned $\TTb$ deformation of $N$CDD models}. However, as already mentioned, there may exist special sub-manifolds of the space of parameters along which one might observe an even slower growth of $\rho\rbr{E}$. In particular, if the undeformed $N$CDD theory has enough parameters $\theta_p$ to fine-tune so that the scaling function takes on the second branch the asymptotic form \eqref{eq:slower_scaling_function}, with $\Gamma_{\ell} > 0$, then
\begin{equation}
    \tilde{E}_\ell\rbr{R} \underset{R\to\infty}{=} - Q R + \sum_{j=\ell}^\infty \frac{\Gamma_j}{R^{2j+1}} \quad \Longrightarrow \quad E_{\ell,\alpha=1/Q}\rbr{R} \underset{R\to0}{=} -\rbr{\frac{Q^{2\ell} \Gamma_{\ell}}{R}}^{\frac{1}{2\ell+1}} + \sum_{k=0}^\infty F_k R^{\frac{2k+1}{2\ell+1}}\;,
    \label{generalf}
\end{equation}
and the density of states will show a large-energy growth proportional to the $1/(2\ell+2)$-th power of the energy
\begin{equation}
    E_{\ell,1/Q}\rbr{R} \underset{R\to0}{\propto} R^{-1/(2\ell+1)} \quad \Longrightarrow \quad \log\rho\rbr{E} \underset{E\to\infty}{\propto} E^{1/(2\ell+2)}\;.
\label{new-UV-criticality}
\end{equation}
It is quite evident that this kind of ground-state energy behaviour cannot describe a \textit{local} UV fixed point. In fact, taking the behaviour described by \eqref{Exotic-scaling-1/3} and substituting it in Eqs. \eqref{stress-energy-components} and \eqref{stress-energy-trace} we get
\beq
\bra T_{\mu}^{\mu} \ket = - \frac{2}{3} \frac{(Q^2 \Gamma_1)^{1/3}}{R^{4/3}} \neq 0\,.
\label{Trace-anomaly}
\eeq
or even more generally, taking \eqref{generalf} we obtain:
\beq
\bra T_{\mu}^{\mu} \ket = -\frac{2\ell}{2\ell+1} \frac{(Q^{2\ell} \Gamma_{\ell})^{1/(2\ell+1)}}{R^{\frac{2\ell+2}{2\ell+1}}}\,.
\label{Trace-anomalygen}
\eeq
This is an undeniable signal of a broken conformal invariance. In addition, this dimensionful quantity diverges in the strict UV limit $R \to 0$. If we then take a look at the corresponding equation of state we find
\beq
\mathcal{P}= 3 \mathcal{E}\,,
\label{EoS-Exotic}
\eeq
or $\mathcal{P}= (2\ell+1) \mathcal{E}$ in the case (\ref{generalf}). This is remarkably different from the equation of state of a relativistic conformal field theory in 1+1 $d$ \eqref{EoS-CFT}. An immediate consequence concerns the propagation of sound. The thermodynamic sound velocity is given by
\beq
c_s^2 =  \left[ \frac{d \mathcal{P}}{d \mathcal{E}}\right]_{\textrm{equilibrium}}
\label{soundvelDef}
\eeq
which, for our equation of state above, gives 
\beq
c_s^2=3 \,,
\label{Exotic-Sound}
\eeq
or $2\ell+1$ in the more general case. Hence, in our units, where the relativistic speed of light is unity, we seem to have superluminal sound propagation\footnote{An interesting precedent is provided by the UV-complete
``wrong-sign'' Nambu-Goto theory studied in
\cite{CooperDubovskyMohsen:2013}, where superluminal propagation
is also found. Although the
microscopic origin of this effect may differ from the
thermodynamic mechanism encountered here, the comparison is
noteworthy.}. Therefore, if we interpreted our system within conventional relativistic hydrodynamics, it would be incompatible with the usual causal bounds. Whether this thermodynamic derivative actually corresponds to the velocity of a propagating hydrodynamic sound mode must, however, be established from an hydrodynamic derivation and an analysis of the characteristic modes. 

Returning to the diverging trace, it is actually more useful to look at dimensionless quantities. In $d$ spatial dimensions, the natural thermal scale for an energy density is $T^{d+1}$, hence in our case $T^2$. We therefore employ the scaled functions introduced in (\ref{PEtilde}), as well as
\beq
 \tilde{\mathcal{J}}(r) = \tilde{\cal E} - \tilde{\cal P}\,.
\label{Dimensionless-EoS}
\eeq
Then, for our exotic scaling \eqref{Exotic-scaling-1/3} we get
\beq
\tilde{\mathcal{J}}(r) \, \propto \, - r^{2/3} \; \longrightarrow 0 \qquad (r \to 0)\,.
\label{Dimensionless-trace-anomaly}
\eeq
and, in the more general case (\ref{generalf}) we have:
\beq
\tilde{\mathcal{J}}(r) \, \propto \, - r^{2\ell/(2\ell+1)} \; \longrightarrow 0 \qquad (r \to 0)\,.
\label{Dimensionless-trace-anomaly-gen}
\eeq
The normalized trace vanishes in the UV. This is not in contrast with \eqref{Trace-anomaly}: the two quantities measure different aspects of the thermodynamics. The first \eqref{Trace-anomaly} measures the absolute magnitude of the ``departure'' from the conformal equation of state while its dimensionless counterpart measures that departure but relative to the natural thermal energy-density scale\footnote{This normalization is analogous to the interaction measure $(\mathcal{E}-3\mathcal{P})/T^4$ commonly used to characterize the equation of state of QCD in $3+1$ dimensions \cite{Bazavov:2009zn}.}.

The vanishing of \eqref{Dimensionless-trace-anomaly} should not be interpreted as an emergence of conformal invariance. In fact, the normalized pressure and energy density defined in \eqref{Dimensionless-EoS} also vanish in the UV, rather than approaching finite non-zero constants as in conventional CFT thermal regime. Moreover,
\beq
\frac{\cal E - \cal P}{\cal E} =-2 \,,
\eeq
remains constant and we still have the same sound velocity \eqref{Exotic-Sound}. Therefore, the equation of state retains a finite relative deviation from relativistic CFTs.

There are still further unusual properties worth emphasizing. Our ``critical'' $\TTb$-deformed 2CDD model exhibits a sub-Cardy behaviour, meaning that the number of states grows parametrically more slowly than in a local 1+1D CFT, for which one would expect Cardy growth with the square root of energy, see Eq. (\ref{eq:Cardy_growth}). In this sense, these new models appear to define an UV regime with an unusually sparse density of states.

\subsection{Anomalous scaling in Lifshitz theories}

It is natural to ask whether the scaling discussed above has appeared previously in QFT and whether it signals a new phase of matter. As we are going to show now, the exotic scaling presented above is reminiscent of \emph{Lifshitz theories}.

Consider a system in $d$ spatial dimensions close to a quantum critical point. There, the only relevant length scale is the \textit{correlation length} with a characteristic correlation time related as $\tau_c \; \propto \; \xi^z$, where $z$ is the {\it dynamical critical exponent} \cite{Sachdev2011,Vojta_2003}. Under a rescaling of all lengths in the system by a common factor $b$, we will have

\beq
\mathbf{x} \to b \mathbf{x}, \qquad \mathbf{\tau} \to b^z \mathbf{\tau}\,.
\label{Anysotropic-Scaling}
\eeq
It is reasonable to assume for the free energy density to be inversely proportional to the correlated space-time volume, which implies that its scaling dimension is $d+z$
\begin{equation}
    f_{\rm sing}\rbr{\xi} \,\propto\, \rbr{\xi^d \tau_{\rm c}\rbr{\xi}}^{-1}\quad \Longrightarrow \quad f_{\rm sing}\rbr{b \xi} = b^{-d-z} f_{\rm sing}\rbr{\xi}\;.
    \label{hyperscaling}
\end{equation}

At finite temperature, imaginary time is compactified on a circle of circumference $R=1/T$.
Let us denote by $\delta$ the distance from the critical point and by $\nu$ the correlation length critical exponent $\xi\rbr{\delta} \,\propto\, \abs{\delta}^{-\nu}$. Then, we can write the following hyperscaling hypothesis for the free energy density \cite{Vojta_2003}
\beq
f_{\textrm{sing}} (\delta, T) = b^{-(d+z)} f_{\textrm{sing}} \left( \delta b^{1/\nu}, T b^z  \right)\,,
\label{hyperscalingQPT}
\eeq
Exactly at the critical point $\delta=0$, if we choose $b=(T_0/T)^{1/z}$ we arrive at\footnote{$T_0$ is a fixed reference temperature within the scaling regime.}
\beq
f_{\textrm{sing}} (0, T)= \left( \frac{T}{T_0}\right)^{(d+z)/z} f_{\textrm{sing}} (0, T_0) \qquad \Longrightarrow \qquad 
f_{\textrm{sing}} (0, T)\, \propto\, T^{1+d/z}\,.
\label{QPTscaling}
\eeq
Therefore, under the usual hyperscaling hypothesis \eqref{hyperscaling}, the thermal exponent is determined by the spatial dimension and the dynamical critical exponent. To compare this scaling with our massive integrable relativistic field theory recall that in our TBA conventions, the thermodynamic free-energy density and the ground-state energy are related as \cite{Zamolodchikov:1989cf}
\beq
E(R) = R f(T = 1/R)\,.
\eeq
Restricting to a single spatial dimension, $d=1$, the corresponding singular contribution then scales as
\beq
E_{\rm sing}(R) = R f_{\rm sing} (0,1/R) \, \propto \, R^{-1/z}\,.
\eeq

Lifshitz theories 
\cite{KachruLiuMulligan2008,Horava_2009a,Horava2009b,Taylor2016}, provide an explicit realization of the anisotropic scaling \eqref{Anysotropic-Scaling}. Consider a free fermionic theory in one spatial dimension with dispersion
\beq
\varepsilon(\mathbf{k}) = A |\mathbf{k}|^z\,, \qquad A >0\,.
\label{Dispersion-Lifshitz}
\eeq
On the thermal cylinder of length $L$ with imaginary-time circumference $R$, its partition function reads
\beq
\lim_{L \to \infty} \frac{\log{Z_{\textrm{Lif}}(R,L)}}{L}= \int_{\mathbb{R}}\frac{dk}{2 \pi} \log{\left( 1+ e^{-R A |k|^z}\right)}\,.
\label{LifshitzPartitionFct}
\eeq
After rescaling $k= (R A)^{-1/z}q$, we get
\beq
\frac{\log{Z_{\textrm{Lif}}}}{L} \; \propto \; R^{-1/z} \,.
\eeq
We can define a quantity directly comparable with our results coming from TBA
\beq
E_{\textrm{Lif}} (R) = - \lim_{L \to \infty} \frac{\log{Z_{\textrm{Lif}}}}{L}\,,
\eeq
and notice the scaling\footnote{Here $R$ is the circumference of the imaginary-time circle, and $E_{\mathrm{Lif}}(R)$ is defined from the thermal partition function. The comparison therefore concerns thermal quantities. No identification with the Casimir energy of the Lifshitz theory on a spatial circle is assumed.}

\beq
E_{\textrm{Lif}} (R) \; \propto \; R^{-1/z} \,,\qquad f_{\textrm{Lif}} (T) \; \propto \; -T^{1+1/z}\,.
\label{GenericLifshitzFermionScaling}
\eeq
{{Choosing}} the dynamical critical exponent $z=3$, we get 
\beq
E_{\textrm{Lif}} (R) \; \propto \; R^{-1/3} \,,\qquad f_{\textrm{Lif}} (T) \; \propto \; -T^{4/3}\,,
\label{LifshitzFermionScalingz=3}
\eeq
which precisely matches the first term in the expansion \eqref{Exotic-scaling-1/3}. Therefore, the UV behaviour of a critically {{$\TTb$-}}deformed {{$N$CDD}} model shares -- at leading order -- the same thermodynamic exponents of a one-dimensional fermionic Lifshitz theory with $z=3$. In the Lifshitz case, these exponents follow from a cubic dispersion, i.e. a consequence of an explicit breaking of Lorentz invariance. 

Our construction instead starts from a relativistic IQFT, and the $\TTb$-deformation preserves the Lorentz invariance of its scattering matrix. The deformation does not introduce a preferred frame or foliation. Determining the dynamical origin of this ultraviolet behaviour requires information beyond the equilibrium free-energy. 

\section{Conclusion}
\label{Conclusion}
In this paper we have studied the UV properties of a family of integrable quantum field theories known as $N$CDD models. The $N\in\mathbb{N}$ in the name refers to the number of hyperbolic blocks in the corresponding scattering matrices, while the CDD part refers to the fact that each block is of CDD type, namely a trivial solution of the usual unitarity and crossing requirements for a single particle theory.

Despite their simple scattering description, the thermodynamics of these models has a remarkably rich structure. We saw that for any $N>1$ the ground-state energy appears to have a square-root branching point at finite temperature $T_{\rm c}\propto 1/R_{\rm c}$, signalling the presence of a Hagedorn growth of states at high energies and a consequent lack of Wilsonian UV fixed point. Additionally, our numerics showed that, at least in some regions of  parameter space, the ground-state energy is, as a function of $R$, $2n$-valued with $n>1$, presenting several branches connected pairwise at branching points $R_{\rm c}^{(l)}$ with $l=1,\ldots,n$ and $R_{\rm c}^{(1)} \equiv R_{\rm c}$. In the examples we looked at, these branches are arranged in $n$ disconnected components, while the critical points appear to be of square-root type and are organised hierarchically with $R_{\rm c}^{(l)}<R_{\rm c}^{(l+1)}$. At present, our exploration cannot exclude the existence of particular parameter-space regions in which the analytic structure of the ground-state energy takes on a more elaborate form. We plan to focus our efforts on a careful study of these properties and of their physical implications in a future work.

Irrespective of the presence or not of  more than $2$ branches in the ground-state energy, we have shown that, for $N>1$ there exist a unique ``physical branch'' with IR asymptotic $E(R) \propto e^{-mR}/\sqrt{mR}$ which, for a generic choice of parameters $\theta_p$ in the CDD blocks \eqref{eq:$N$CDD_S_matrix}, is connected through a square-root branching point at $R_{\rm c}>0$ to a second branch with linearly divergent IR behaviour $\tilde{E}(R)\sim -QR$. Physically, this means that if we start with our system at thermal equilibrium and adiabatically increase the temperature, we are going to reach a limiting temperature beyond which our thermodynamic description breaks down. This is reflected in an exponential, Hagedorn growth of the density of states.

The additional real solutions of the TBA equation should not automatically be interpreted as competing physical vacua, see e.g. \cite{Barbon:2020amo,Chakraborty_2022} for discussion on the case of $\TTb$-deformed theories. In the thermal channel the free-energy density is \(f(T)=T E(1/T)\), and the specific heat density is \(c_V=-R^2E''(R)\). The secondary branch connected to the physical one at a square-root singularity has \(c_V<0\) near \(R_{\rm c}\), excluding its interpretation as canonical equilibrium, where the heat capacity must be non-negative because it measures energy fluctuations. Complementary evidence comes from the infrared expansion \(E(R)=-QR+\Gamma_1/R^3+\cdots\), which gives \(c_V(T)=-12\Gamma_1T^3+\cdots\). Thus, branches with \(\Gamma_1>0\) are also thermodynamically inadmissible at sufficiently low temperatures. For parameter values yielding \(\Gamma_1<0\), however, this particular obstruction disappears in the infrared, motivating further investigation of their stability in view of a possible phase transition at $\Gamma_1=0$. Note that a positive specific heat alone does not establish physical admissibility, and consequently a sign change of \(\Gamma_1\) does not automatically produce a non-analyticity of the equilibrium free energy. The question of the physical significance of the multiple real solutions of the TBA equation is interesting, particularly considering the fact that physical systems with negative specific heat are known, e.g. the self-gravitating system of Thirring \cite{Thirring:1970zz} and related models with long-range interactions -- see also \cite{Dauxois_2002} -- which are deeply connected with the issues of non-extensivity and ensemble inequivalence. Additional analysis of the $N$CDD models is needed to clarify these points and we plan to return to this in future publications.

We have then shown that once such singular or Hagedorn point has been found, if the theory is perturbed by $\TTb$, it is possible to fine-tune  the $\TTb$ coupling in such a way as to eliminate the square-root branching point of the ground-state energy and replace it with a high temperature scaling which goes as a power of the temperature smaller than 1. In this case, the theory is UV-complete but the ground-state energy and the density of states scale in a novel fashion. 
Our results are supported both by analytical and numerical computations and clearly identify a high-temperature regime distinct from that of an ordinary two-dimensional CFT.

The unconventional/exotic ultraviolet scaling found here admits a useful comparison with quantum critical system and Lifshitz theories. In particular, its thermodynamic exponents coincide with those of a one-dimensional fermionic Lifshitz theory with dynamical exponent $z=3$. The mechanism underlying these behaviours are, however, different. In the Lifshitz example, the scaling follows from a cubic dispersion and an anisotropic scaling of space and time. Our construction instead starts from a relativistic IQFT, and the $\TTb$-deformation introduces a multiplicative CDD-factor depending only on rapidity difference, thereby preserving the Lorentz invariance of the S-matrix. Indeed, the agreement of the thermodynamic exponents does not imply that the critically deformed theory has the same microscopic dynamics. The deformation introduces a new length scale, set by the $\TTb$ coupling $\ell_{\TTb} \sim \sqrt{\alpha}$, which has been interpreted as a minimal length associated to the extended nature of the short-distance degrees of freedom suggesting a controlled form of non-locality \cite{GrosseGandalf_2007,Dubovsky:2012wk, Dubovsky_2013,Cardy:2020olv}. In our construction, the critical value of the deformation seems to tune this ``minimal length'' in precisely such a  way that the Hagedorn growth of the original $N$CDD theory is removed and the exotic ultraviolet regime emerges. Thus, our models and the Lifshitz example exhibit the same thermodynamic exponents, despite their different microscopic constructions.

The contrast between asymptotic safety \cite{Weinberg1979,Reuter1998,NiedermaierReuter2006} and asymptotic fragility scenarios \cite{Dubovsky:2012wk,Dubovsky_2013,Dubovsky:2017cnj} provides a useful perspective on these results. The first case describes ultraviolet completion through a Wilsonian RG fixed point with a finite number of relevant directions. In the setting of local IQFTs, a CFT supplies the UV fixed point. Instead, in the latter case, even though scattering amplitudes remain well defined at arbitrarily high-energies, we have a non-local short-distance structure and an Hagedorn behaviour which prevents a conventional UV completion. This is the case of $\TTb$-deformed IQFTs. The models studied here show that locality and UV completeness need not to occur together: the $N$CDD models retain local observables despite their Hagedorn behaviour, while the critically $\TTb$-deformed counterparts remove the thermodynamic obstruction, although their strict locality is doubtful. Indeed, locality and UV completeness emerge as separate questions.
This distinction also has a natural counterpart in algebraic quantum field theory, where locality and phase-space conditions such as nuclearity are separate requirements: locality constrains the commutativity of spacelike separated observables, whereas nuclearity controls the local density of states and has implications for the existence of thermal equilibrium states \cite{Haagbook:1996hvx,alazzawi2016inversescatteringlocalityintegrable,BOSTELMANN_2011,Fewster2016SplitProperty}. Therefore, the critically deformed models provide candidates for non-Wilsonian UV completions: their thermodynamics extends to arbitrarily high temperatures with a well-defined scaling, although a conventional local UV fixed-point description is not established.

There are many interesting questions that follow from this research. Although the critical $\TTb$ deformation studied here gives rise to a novel ultraviolet regime, it comes with an important caveat. The required fine-tuning, $\alpha=1/Q>0$, corresponds, in our conventions, to the so-called wrong-sign $\TTb$-deformation. This sign is well known to lead to a complexification of the finite-volume excited-state spectrum at sufficiently high energies, a phenomenon which has been discussed as a possible signal of a breakdown of unitarity \cite{Jiang_2021}. This raises an important question concerning the physical interpretation of the ultraviolet regime found here. However, the excited-state spectrum of the undeformed $N$CDD models has not yet been characterised, and it is therefore not clear whether the same mechanism takes place in the present setting, or how it might be modified by the underlying $N$CDD structure. Understanding the excited-state spectrum of these theories and its evolution under the critical $\TTb$ deformation is thus an important open problem.

We would also like to extend and refine the mathematical proofs presented here and also the numerical work, which for now centres mainly on the $2$CDD model for one particular choice of parameters. There is work to be done on understanding further the structure of the ground state energy in these theories, for example the physical meaning of its multiple disconnected branches. 
Also very interesting is to investigate how the new behaviour of the ground-state energy found here extends to thermodynamic and hydrodynamic quantities of physical interest. This is work in progress and  numerically challenging, since the cancellation of the square-root branching point requires extremely precise tuning of parameters. More generally, it would be interesting to understand better what other fundamental properties (ie locality) these IQFTs have. We think that the ``semi-classical Bethe models'' presented in \cite{Doyon_2024,Doyon:2026DHY} can be considered as classical analogues of the models discussed here.  In particular, within the framework of \cite{Doyon_2024}, a natural counterpart of our model can be constructed by taking the square of the Lieb-Liniger scattering amplitude and adding a hard-rods contribution. The resulting two-body scattering shift reads
\beq
\varphi(k)
=
\frac{4c}{k^2+c^2}-a,
\qquad a>0.
\eeq
The hard-rods deformation, entering through the parameter $a$, makes the scattering shift negative for sufficiently large momentum differences $k$. In the conventions of \cite{Doyon_2024}, negative scattering
shifts correspond to a reduction of the effective available space and can lead to a non-injective map between physical and
asymptotic coordinates, with the associated emergence of multiple classical trajectories. This is precisely the regime whose microscopic interpretation remains to be understood. A comparison between these classical systems and the quantum models considered here may therefore provide valuable insight into the microscopic origin of the difficulties associated
with the ``wrong-sign'' in both cases.

\medskip 
The ``exotic" scaling of the ground state energy that we have investigated here strongly suggests that these models correspond to infinitely many new fixed points in the  space of integrable field theories \cite{Smirnov:2016lqw}. Do these constitute a new infinite hierarchy of quantum phases of matter?

We hope to return to all these questions in future work. 

\medskip 
\noindent{\bf Acknowledgements:} We are grateful to Konstantinos Chalas, Luka Paljk, Friedrich H{\"u}bner, Takato Yoshimura, Gandalf Lechner, Roberto Tateo and Chris Fewster for useful discussions. Fabio Sailis acknowledges the support of the Grant No. QN202600201 from Hefei National Laboratory and Shanghai Research Center for Quantum Sciences. 
\appendix

\section{Our implementation of the PALC method}
\label{PALC-theory}

Even though good reviews of the pseudo-arc length continuation (PALC) method can be found in \cite{Camilo:2021gro,Cordova:2021fnr} we include here a brief summary of the numerical method we developed. This is not meant as a comprehensive guide. We refer the interested reader to our main reference source \cite{PALCbook} which treats in full detail and generality all the theory and the implementations discussed below. 

\subsection{Theory}

 The TBA equation is a non-linear integral equation for the ``pseudo-energy'' $\varepsilon(\ta|R)$ where $\ta$ is the rapidity variable and $R$ is the circumference of the spatial circle. For a one-particle theory of mass $M=1$ as already stated in the main text the fermionic TBA reads

\beq
\varepsilon (\ta)= R \cosh{\ta} - \intop_{\mathbb{R}} \frac{d \ta'}{ 2 \pi} \varphi(\ta - \ta') L(\ta')\,,
\eeq
with  $L(\ta)= \log(1 + e^{ -\varepsilon (\ta) })$. Clearly a numerical implementation requires us to truncate the real line $\ta \in \mathbb{R}$ and choose a sufficiently large finite interval $-\ta_{\rm max} \leq \ta \leq \ta_{\rm max}$. The legitimacy of this truncation is guaranteed by {{the rapid decay properties of the $L$-functions at large $|\ta|$ and by the properties of the kernel $\varphi(\theta)$ which is typically picked around a value or values of $\theta$}}. Then we need to discretize this interval properly, replacing the continuous function by its values on a finite grid
\beq
\varepsilon_i =\varepsilon(\theta_i) \,,\qquad i=1, \dots, N\,.
\eeq
In this way, the integral is replaced by a numerical quadrature. In \cite{Camilo:2021gro} we find
\beq
H_k(\varep,R)= - \varep_k +R \cosh{\ta_k}- \frac{1}{2 \pi} \sum_l \Delta \ta \varphi_{kl} \log{\left(1+ e^{-\varep_l}\right)}=0\,,
\label{eq:numericalTBA}
\eeq
{ where $\varphi_{kl}:=\varphi(\theta_k-\theta_l)$}.
Hence, starting from a  single continuous equation, we end up with $N$ non-linear algebraic equations. In vector form, we are then trying to solve the problem
\beq
\mathbf{H}(\mathbf{y},\lambda)=0\,, \qquad \mathrm{with }\quad \mathbf{y}\in \mathbb{R}^N\,,\lambda\in \mathbb{R} \,.
\label{abstractTBAnumerical}
\eeq
For us {$\mathbf{y}$ is the vector with components $\epsilon_i$} and $\lambda=R$. Considering the fact that $R$ is allowed to vary we have then $N$ equations {with} $N+1$ unknowns. Given this set-up we now want to implement a \textit{continuation method} \cite{PALCbook}. Supposing the solution of the system \eqref{abstractTBAnumerical} $\mathbf{H}(\mathbf{y_0},\lambda_0)$ is known for a given value $\lambda_0$, a continuation method tries to use  {this information} to find a nearby solution. For instance, take $\lambda_1= \lambda_0 +\Delta \lambda$. If $\Delta\lambda$ is small enough, one expect the new solution to be close to $\mathbf{y}_0$ and one can henceforth use $\mathbf{y}_0$ as the initial guess to solve $\mathbf{H}(\mathbf{y},\lambda)$. The procedure is then repeated. Here the physical parameter $\lambda$ itself is used to parametrize the family of solutions. This is the traditional approach to solving the TBA equations numerically. But this method has some clear limitations: it works only when the physical parameter remains a good local coordinate for the solution curve.

Now, if we consider $\mathbf{H}$ as a function $\mathbf{H}: \mathbb{R}^{N+1} \to \mathbb{R}^N$, acting on the complete vector 
\beq
\mathbf{z}= \begin{pmatrix}
    \mathbf{y}\\ 
    \lambda
\end{pmatrix}
\in \mathbb{R}^{N+1}
\eeq
The solution set will be $\mathcal{C}= \left\{ \mathbf{z} \in \mathbb{R}^{N+1}: \; \mathbf{H}(\mathbf{z}) =0\right\}$\,, i.e. a set of $N$ independent equations constraining $N+1$ variables. This leaves precisely one free parameter and therefore one expects $\mathcal{C}$ to be an implicitly defined curve, i.e the zero-set of the equations \eqref{abstractTBAnumerical}. Then if the Jacobian of $\mathbf{H}$ has rank $N$, the zero set is locally a smooth one-dimensional curve. This is precisely the set-up of \cite{Camilo:2021gro}: we have $N$ TBA equations in an $N+1$-dimensional space $(\varep,R)$ which define the TBA solution curve. Given $\mathbf{H}=(H_1, \dots, H_N)$ and the coordinates $z_1,\dots,z_N,z_{N+1}$, the {Jacobian matrix} of dimension $N \times (N+1)$ will be 
\beq
J= D \mathbf{H}: = \begin{pmatrix}
    \frac{\p H_1}{\p z_1} & \cdots & \frac{\p H_1}{\p z_{N+1}}\\
    \vdots & \ddots & \vdots \\
    \frac{\p H_N}{\p z_1} & \cdots & \frac{\p H_N}{\p z_{N+1}}
\end{pmatrix}\,.
\eeq
At a regular point\footnote{We call a point ``regular'' if the matrix at the point has its largest possible rank $\textrm{rank}[J]=N$.} $\textrm{dim}[\textrm{ker}(J)]=(N+1)-N=1$, i.e. the Jacobian's null space is one-dimensional. This one-dimensional null-space is precisely the \textit{tangent direction} to the solution curve\footnote{There is only one tangent direction up to a sign.}. Separating the Jacobian as 
\beq
J= \left[ J_{\textbf{y}} |\mathbf{H}_{\lambda} \right]\,,
\label{Jacobian1}
\eeq
where $J_{\textbf{y}}= \frac{\p \mathbf{H}}{\p \mathbf{y}}$ is a $N \times N$ matrix and $\mathbf{H}_{\lambda}= \p\mathbf{H}/\p \lambda$ is an additional column, a ``natural'' continuation would require that we can write $\mathbf{y}= \mathbf{y}(\lambda)$ {locally}. Differentiating \eqref{abstractTBAnumerical} w.r.t. $\lambda$ we get
\beq
J_{\mathbf{y}} \frac{\p \mathbf{y}}{\p \lambda}+ \mathbf{H}_{\lambda}=0 \quad \Longrightarrow  \quad \frac{\p \mathbf{y}}{\p \lambda}= - J_{\mathbf{y}}^{-1} \mathbf{H}_{\lambda}\,,
\eeq
provided that $J_{\mathbf{y}}$ is \textbf{invertible}. This is the key: if $\mathrm{det}J_{\mathbf{y}}=0$ the inverse does not exist and the representation $\mathbf{y}= \mathbf{y}(\lambda)$ breaks down. This does not necessarily mean that the solution curve does not exist. It only means that $\lambda$ is not a good coordinate anymore on the curve. This is precisely the problem we meet with the $N$CDD models \cite{Camilo:2021gro,Cordova:2021fnr}: at a simple turning point, the $N \times N$ Jacobian w.r.t. to the pseudo-energy loses maximal rank and the implicit function representation fails. Indeed, this is the situation described in Section \ref{Section2}: at a certain parameter-dependent value $\lambda_*$ the TBA solution develops a fold or turning point, i.e. a point where the smooth solution curve turns around w.r.t. the chosen physical parameter. Locally, one expects 
\beq
\lambda- \lambda_* \sim a (s-s_*)^2 \quad \Longrightarrow \quad s-s_* \sim \pm \sqrt{\lambda -\lambda_*}\,.
\eeq
Therefore, an observable depending regularly on $s$ {and having non-vanishing first derivative with respect to $s$}, naturally develops two square-root branches as a function of $\lambda$\footnote{This situation should not be confused with the case of a \textit{bifurcation}, which, in contrast, is a point where genuinely different solution curves intersect or branch.}. The obvious solution to this issue is to stop using $\lambda$ as the parameter. It is better to introduce a new curve parameter $s$ such that $\mathbf{z}=\mathbf{c}(s)$ with
\beq
\mathbf{H}[\mathbf{c}(s)]=0\,.
\label{arclengthdef1}
\eeq
We take $s$ to be the \textit{geometric arclength}, i.e. a measure of the distance travelled along the curve. In an Euclidean parametrization $|| d \mathbf{c}/d s||=1$ and differentiating \eqref{arclengthdef1} we get
\beq
J [\mathbf{c}(s)] \frac{d \mathbf{c}}{ds}=0\,.
\label{arclengthdef2}
\eeq
Defining the \textit{tangent vector} $\mathbf{t}(s)=d \mathbf{c}/d s$ we have then obtained  the defining equations for the arclength-parametrized solution curve \cite{Camilo:2021gro}:
\beq
J \mathbf{t}=0 \,, \qquad \textrm{with} \quad || \mathbf{t}||=1\,.
\label{arclengthdef3}
\eeq
This equation completely determines the tangent vector to the solution curve up to an overall sign. Furthermore, one does not actually need to compute the full geometric arclength. This would require integrating exactly the differential equation $\dot{\mathbf{c}}=\mathbf{t}$. A numerical approximation to this idea is more than enough, i.e. we can just employ a {\it pseudo-arclength continuation} \footnote{The ``pseudo'' reflects that the numerical continuation coordinate is constructed just locally through tangent constraints rather than by integrating exactly the geometrical arclength.}.

Locally, at a known point $\mathbf{z}_n$ on the solution curve, we know the tangent $\mathbf{t}_n$. We {demand} that the next point advances approximately by a prescribed distance $\Delta s$ along the tangent that we call the \textit{continuation step length}. Again, notice that this is not a change in the physical parameter $\lambda$ but a step in the artificial parameter measuring progress along the full solution curve. What is needed now is a \textit{predictor-corrector method}. We implement an \textit{Euler predictor} that uses first-order linear extrapolation along the tangent. From the point $\mathbf{z}_n$ we compute
\beq
\mathbf{z}_{\rm{pred}}=\mathbf{z}_n + \Delta s \mathbf{t}_n\,.
\label{Eulerpredictor}
\eeq
Obviously, $\mathbf{H}(\mathbf{z}_{\rm{pred}})$ will not be zero in general because the actual solution curve is not a straight line. Here the \textit{Newton corrector} enters the game. If $\mathbf{G}(\mathbf{z})=0$ is a square-system (the number of equations equals the number of unknows), near the approximate solution $\mathbf{z}^{(k)}$, linearizing we get
\beq
\mathbf{G}\left(\mathbf{z}^{(k)}+ \delta \mathbf{z} \right) \simeq \mathbf{G} \left(\mathbf{z}^{(k)} \right) + D \mathbf{G}\left(\mathbf{z}^{(k)} \right) \delta \mathbf{z}\,.
\label{Newtoncorrector1}
\eeq
If we then want the next approximation to fulfill $\mathbf{G}\left(\mathbf{z}^{(k)}+ \delta \mathbf{z} \right) \simeq0$ we need to solve the linear system
\beq
D \mathbf{G} \delta \mathbf{z}= - \mathbf{G}\,,
\label{Neqqtoncorrector2}
\eeq
for $\delta \mathbf{z}$ and then update $\mathbf{z}^{(k+1)}= \mathbf{z}^{(k)}+ \delta \mathbf{z} $. This is a {Newton iteration} that is usually repeated until the correction or residual is small enough. This method is very fast and efficient if one starts sufficiently close to a regular point. But our system is not a square-system: \eqref{abstractTBAnumerical} are a set of $N$ equation for $N+1$ unknows. Indeed, the ordinary Newton inversion cannot directly be used because the Jacobian \eqref{Jacobian1} is rectangular. There are mainly two ways to approach this problem. The first one is called \textit{Moore-Penrose Newton corrector} and it is a direct matrix generalization of matrix inversion to rectangular matrices. This is the method implemented in \cite{Camilo:2021gro}. The second solution consists in adding a new equation constraining the pseudo-arclength, making in this way the new augmented system a square one. This is the method used in \cite{Cordova:2021fnr} and it is also the implementation we chose in our codes. We impose 

\beq
\mathbf{g}(\mathbf{z}) = \mathbf{t}_n^{\rm{T}} (\mathbf{z}- \mathbf{z}_n) - \Delta s= 0\,,
\label{borderedCorrectoreq1}
\eeq
or equivalently, from \eqref{Eulerpredictor}
\beq
\mathbf{t}_n^{\rm{T}}(\mathbf{z}- \mathbf{z}_{\rm pred})=0 \,,
\label{borderedCorrector2}
\eeq
i.e. the corrected point must lie on the hyperplane through the predictor that is perpendicular to the old tangent. Then, the augmented full system becomes 
\beq
\mathbf{G}(\mathbf{z})= \begin{pmatrix}
    \mathbf{H}(\mathbf{z}) \\
    \mathbf{g}(\mathbf{z})
\end{pmatrix} =0\,.
\label{borderedCorrector3}
\eeq
This explicit pseudo-arclength constraint is used in \cite{Cordova:2021fnr} for their TBA continuation (see Appendix C, equation C.6). The bordered Jacobian reads
\beq
D \mathbf{G}= \tilde{J}= \begin{pmatrix}
   D \mathbf{H} \\
    \mathbf{t}_n^{\rm{T}}
\end{pmatrix} \,.
\label{borderedJacobian}
\eeq
This is the essence of a \textit{bordered} PALC system. At each Newton step we solve
\beq
\begin{pmatrix}
    D\mathbf{H}(\mathbf{z}^{(k)}) \\
    \mathbf{t}_n^T
\end{pmatrix} \delta \mathbf{z}= -
\begin{pmatrix}
    \mathbf{H}(\mathbf{z}^{(k)}) \\
    \mathbf{g}(\mathbf{z}^{(k)})
\end{pmatrix}\,,
\label{borderedPALC1}
\eeq
and then update $\mathbf{z}^{(k+1)}= \mathbf{z}^{(k)}+ \delta \mathbf{z}$\,. At a regular simple fold, the bordered Jacobian remains nonsingular under the usual transversality condition and the continuation can then progress through the turning point (see \cite{PALCbook} for a proof).

\section{Numerical analysis of the \texorpdfstring{$2$CDD}{2CDD} model}
\label{Numerics}

This appendix is devoted to the numerical implementation, the extraction of the numerical data and the main numerical results obtained. The continuation algorithm itself, including the predictor-corrector construction and the augmented Newton system, have been discussed in Appendix \ref{PALC-theory}.

\subsection{Numerical implementation and the extraction of the observables}

 Exploiting the parity of the pseudonenergy, the TBA was discretized on the half rapidity interval $0 \leq \ta \leq \ta_{\rm max}$ using a uniform trapezoidal grid and the reflected kernel
\beq
 K(\ta,\ta')= \varphi(\ta- \ta') + \varphi(\ta+\ta')\,,
\eeq
 which reproduces the full line convolution for an even pseudo-energy\footnote{For numerical stability the actual continuation is performed in the equivalent variables $u(\ta)= \epsilon(\ta) - R \cosh{\ta}$, and $x= \log{R}$, rather than directly in $(\epsilon,R)$}. Each run was initialized on the regular primary branch \eqref{eq:standard_asymptotic} and subsequently continued through the fold onto the non-standard branch \eqref{eq:non_standard_asymptotics}. A run is characterized by various numerical inputs: the grid truncation $\ta_{\rm max}$ and grid step $\Delta \ta$, the initial inverse temperature $R_0$, the target radius on the secondary branch $R_{\rm max}^{\rm secondary}$, the continuation step parameter $\Delta s$ and the nonlinear corrector tolerance, $\rm tol$. Clearly, different choices of the numerical parameters are used depending on the observable under consideration. The fold coordinates and the leading large-$R$ behaviour of the free-energy \eqref{eq:second_branch_asymptotics_full} are already stable on comparatively inexpensive grids, while the extraction of the inverse-power subleading corrections requires a progressively finer rapidity discretization and a longer continuation of the secondary branch.
\medskip

After a run we are able to extract the main numerical observables
\beq
R_c\,,\qquad E_c\,,\qquad Q\,,\qquad \Gamma_1\,,\qquad \Gamma_2\,,\dots
\label{numerical observables}
\eeq
using different procedures. The Hagedorn inverse temperature $R_c$ and the corresponding free-energy are first bracketed by the minimum sampled value of $R$ and then refined by a local polynomial interpolation in the PALC continuation parameter. The resulting local branch geometry is then checked against the expected square-root form \eqref{square-root-near-fold}. The leading linear coefficient $Q$ of the secondary branch \eqref{eq:second_branch_asymptotics_full} is instead determined independently from the finite-$R$ tail. In the large-$R$ limit we define the limiting profile {
\beq
\tilde{q}(\ta)= - \lim_{R\to\infty}\frac{\varepsilon(\ta|R)}{R}
\eeq
on its compact support $[0,\Lambda]$. The TBA-like equation (\ref{eq:small_q_eq}) then reduces to the auxiliary free-boundary problem
\beq
\tilde{q}(\ta)
=
-\cosh{\ta}
+
\int_0^\Lambda \frac{d\ta'}{2\pi}
K(\theta,\theta')
\tilde{q}(\ta')\,,
\qquad
\tilde{q}(\Lambda)=0\,,
\label{large-R-free-boundary}
\eeq
where we have again used parity to restrict the problem to the positive half-line \cite{Camilo:2021gro}. The coefficient $Q$ is then obtained from
\beq
Q=
\frac{1}{\pi}
\int_0^\Lambda d\ta\,\cosh{\ta}\,\tilde{q}(\ta)\,,
\label{large-R-Q}
\eeq}
so that $\tilde{E}(R)/R\to -Q$ (recall \eqref{SecondBranch1}). We denote by $N_{\rm supp}$ the number of intervals used to discretize the positive support $[0,\Lambda]$, so that the corresponding grid contains $N_{\rm supp}+1$ points. For each value of $N_{\rm supp}$, the endpoint $\Lambda$ is determined by imposing the free-boundary condition $F(\Lambda)=0$. The grid spacing is then $h=\Lambda/N_{\rm supp}$. Since $\Lambda$ approaches a finite value as the discretization is refined, $h^2$ scales as $N_{\rm supp}^{-2}$ and the final value of $Q$ can be obtained by extrapolating the numerical results to $N_{\rm supp}^{-2}\to0$. In this way the leading coefficient can be determined without relying on how far the finite-$R$ PALC branch has been continued.

A second set of numerical parameters enters only in the post-processing of the secondary branch. The asymptotic data are analysed over fitting windows

\beq
R_{\min}^{\rm fit}\leq R\leq R_{\max}^{\rm fit}\,,
\eeq
using fits of the form
\beq
\tilde{E}_{\rm fit}(R)
=
-Q_{\rm fit}R
+c_0^{\rm fit}
+\frac{\Gamma_1^{\rm fit}}{R^3}
+\frac{\Gamma_2^{\rm fit}}{R^5}
+\frac{\Gamma_3^{\rm fit}}{R^7}
+\cdots\,.
\label{numericalasymptotic1}
\eeq
Here $Q_{\rm fit}$ and $c_0^{\rm fit}$ can be treated as  nuisance parameters, namely free parameters whose expected values we know from previous analysis (see eq.\eqref{eq87}-\eqref{Exotic-scaling-1/3}).
The independently determined value of $Q$ is then used as a reference for $Q_{\rm fit}$, while $c_0^{\rm fit}$ provides an additional check of the absence of a constant term in the asymptotic expansion. We will denote by $P=(3,5)$ or $P=(3,5,7)$ the choice of inverse powers retained in a given fit. A subleading coefficient is accepted only when its value remains stable under changes of the fitting window and of the fitting basis. Higher subleading coefficients are extracted only when the preceding coefficients are known with sufficient accuracy, by analysing the corresponding subtracted residuals.

\subsection{Reference benchmark}

In this section we describe our fit of the parameters \eqref{numerical observables}. We start by setting the model parameters to the same values employed in \cite{Camilo:2021gro},
\beq
\ta_0=\frac{1}{2}\,,
\qquad
\gamma=\frac{3\pi}{20}\,.
\label{refpoint1}
\eeq
Our  input values are:
\begin{align}
\ta_{\max}=14\,,\qquad
\Delta\ta=\frac{1}{640}\,,\qquad
& R_0=2\,,\qquad
R_{\rm max}^{\rm secondary}\simeq150\,,
\nonumber\\
ds_{\rm initial}=ds_{\rm max}=0.006\,,\qquad
& \textrm{tol}=10^{-14}\,.
\nonumber
\end{align}
The rapidity grid therefore contains $8961=14\times640 + 1$ points on the  interval $0\leq\ta\leq14$. The benchmark plots are reported in Figures \ref{PALC-benchmark-1} and \ref{PALC-benchmark-zoom}. The value of $R_c$ is obtained by fitting the function \eqref{square-root-near-fold}, giving
\beq
R_c\simeq0.61477727\,,
\eeq
which is consistent with \cite{Camilo:2021gro}. For the independent determination of the leading coefficient $Q$, the free-boundary problem \eqref{large-R-free-boundary} was solved using
\beq
N_{\rm supp}
=300,450,600,800,1000,1200,1600,2000\,.
\eeq
As explained earlier, the resulting values were extrapolated as $N_{\rm supp}^{-2}\rightarrow 0$. Demanding stability of the extrapolation as the grid becomes finer leads to
\beq
Q=2.874822857791(1)\,.
\eeq
This independent calculation gives us a reference value for the linear coefficient before considering the much smaller inverse-power corrections. For the estimation of $\Gamma_1$ we performed a two-dimensional scan over the fitting windows
\begin{align}
R_{\min}^{\rm fit}
&\in
\{18,20,22.5,25,27.5,30,32.5,35,37.5,40\}\,,
\nonumber\\
R_{\max}^{\rm fit}
&\in
\{110,115,120,125,130,135,140,145,150\}\,.
\nonumber
\end{align}
We retained only the windows satisfying
\beq
\frac{R_{\max}^{\rm fit}}{R_{\min}^{\rm fit}}>2.2\,,
\qquad
N_{\rm points}\geq70\,,
\eeq
where $N_{\rm points}$ is the number of PALC points contained inside the fitting window. 
In each window we performed the fit \eqref{numericalasymptotic1} using both
\beq
P=(3,5)
\qquad\text{and}\qquad
P=(3,5,7)\,.
\eeq
The chosen fit leaves both $Q_{\rm fit}$ and $c_0^{\rm fit}$ as nuisance parameters. We then require $Q_{\rm fit}$ to be compatible with the independent value of $Q$ obtained from the free-boundary problem and $c_0^{\rm fit}$ to remain compatible with zero. Fits in which the linear coefficient is fixed to the independent value of $Q$, or in which the constant term is fixed to zero, are also used as additional numerical checks. A coefficient is accepted only if it forms a plateau. By this we mean that its fitted value remains stable when $R_{\min}^{\rm fit}$ is shifted at fixed $R_{\max}^{\rm fit}$, and also when the fitting basis is enlarged from $(3,5)$ to $(3,5,7)$. This criterion is important because a single finite-window fit can have a very small residual and still give a biased coefficient because of the correlations between the linear term, the constant term and the different inverse powers.

Three neighbouring windows in the stable region give
\beq
0.0324858976\,,
\qquad
0.0324859011\,,
\qquad
0.0324858991\,,
\eeq
with relative spread $1.1\times10^{-7}$. The independent $(3,5)$ analysis gives a compatible plateau, with a difference of order $10^{-8}$. Taking into account both the stability under changes of the fitting window and the variation between the two fitting bases, we estimate
\beq
\Gamma_1=0.03248591(5)\,.
\eeq
\begin{figure}
    \centering
    \includegraphics[width=0.67\linewidth]{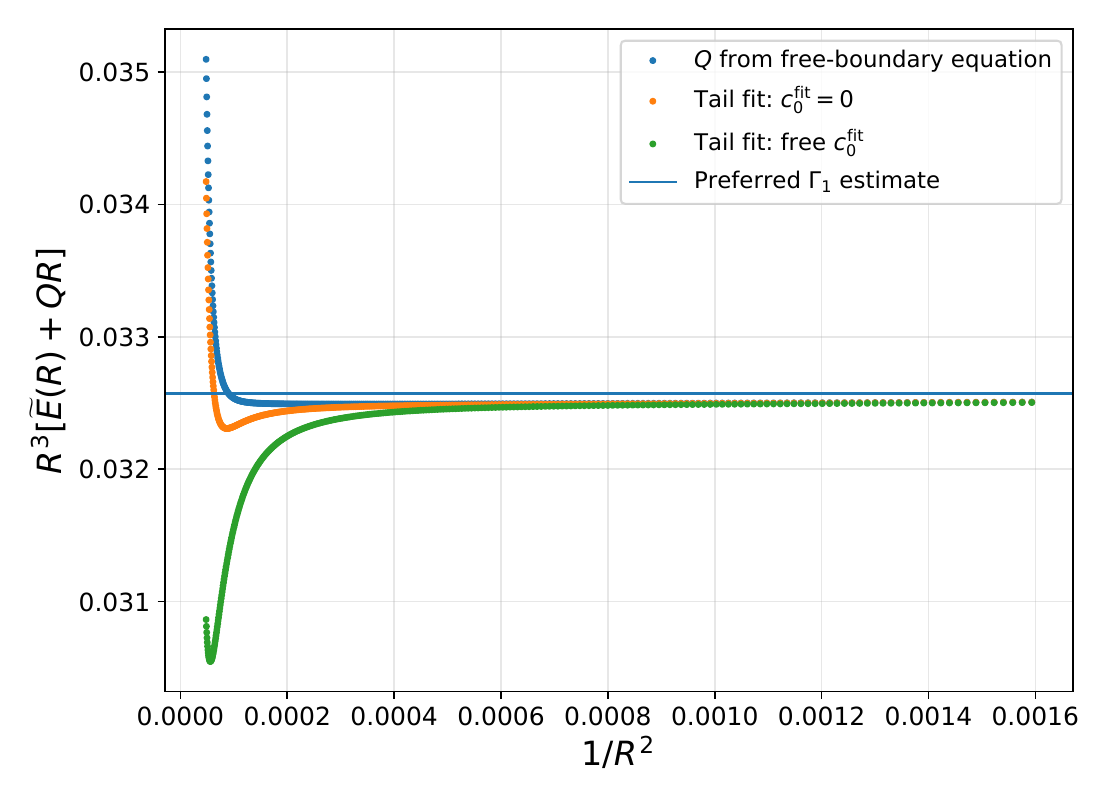}
    \caption{The function (\ref{gamma1}) at the reference point $\theta_0=1/2$ and $\gamma=3\pi/20$. The quantity $R^3[\tilde{E}(R)+QR]$ is plotted against $1/R^2$ and approaches $\Gamma_1$ for $R\to\infty$. The different curves correspond to different prescriptions for the leading and constant terms and provide a check of the stability of our method.}
    \label{PALC-benchmark-sub}
\end{figure}

Figure \ref{PALC-benchmark-sub} illustrates how the coefficient $\Gamma_1$ is fitted. Indeed, neglecting higher corrections, we compute

\beq
R^3\left[\tilde{E}(R)+QR\right]
=
\Gamma_1+\frac{\Gamma_2}{R^2}
+\frac{\Gamma_3}{R^4}
+\cdots\,,
\label{gamma1}
\eeq

so that all fits settle at the value $\Gamma_1$ for $R$ large. In the same plateau region the fitted nuisance constant is of order $10^{-13}$ and is therefore compatible with the absence of a constant term at the numerical resolution of the benchmark. The extraction of $\Gamma_2$ through a sequential subtraction
of the leading terms is particularly sensitive to numerical uncertainties. Indeed, errors in the independently determined
coefficients $Q$ and $\Gamma_1$ are amplified according to

\beq
\delta\Gamma_2(R)
\simeq R^6\delta Q-R^2\delta\Gamma_1\,,
\eeq

where $\delta Q$ and $\delta\Gamma_1$ denote the errors in the corresponding input coefficients. To avoid relying on this subtraction, we performed an additional simultaneous fit of the unsubtracted ground-state energy, allowing both the linear coefficient and the constant term to vary freely. More precisely, we fitted

\beq
\tilde{E}_{\rm fit}\rbr{R}
=
-Q_{\rm fit}R+c_0^{\rm fit}
+\frac{\Gamma_1^{\rm fit}}{R^3}
+\frac{\Gamma_2^{\rm fit}}{R^5}
+\frac{\Gamma_3^{\rm fit}}{R^7}
+\frac{\Gamma_4^{\rm fit}}{R^9}\,.
\eeq

For the reference benchmark, using the finest rapidity discretisation $\Delta\ta=1/640$, we considered 492 points in the interval
$18.03\leq R\leq144.43$. The resulting coefficients are

\beq
Q_{\rm fit}=2.874822857790463\,, \qquad 
c_0^{\rm fit}=-1.55\times10^{-13}\,,
\eeq

\beq
\Gamma_1^{\rm fit}=0.0324859435\,, \qquad
\Gamma_2^{\rm fit}=0.013194493\,.
\eeq

The fitted linear coefficient agrees with the independent free-boundary determination of $Q$ to within
$3\times10^{-13}$, while the fitted constant is compatible with zero. Furthermore, imposing $c_0^{\rm fit}=0$ independently gives $\Gamma_2^{\rm fit}=0.013216903$, providing a consistent check of the simultaneous extraction. We also examined the stability of the fitted coefficients under variations of the fitting window and of the fitting prescription. While $\Gamma_1$ exhibits a considerably stronger plateau, the extraction of $\Gamma_2$ remains more sensitive to these choices. We therefore regard $\Gamma_2\simeq1.3\times10^{-2}$ as an indicative numerical estimate, rather than assigning it a precision comparable to that of $\Gamma_1$.\\

Putting all results of our analysis together we get the following best fit:

\beq
\boxed{
\tilde{E}(R)
=
-2.87482285779(1)\,R
+\frac{0.03248591(5)}{R^3}
+\frac{0.013}{R^5}
+O(R^{-7})
}
\eeq

with no detectable constant term. The coefficient $\Gamma_2$ should be regarded as an indicative numerical estimate, as discussed above. This run is used as the reference benchmark for the Python PALC code before exploring the wider $2$CDD parameter space.

\subsection{Exploration of the parameter space}

\label{sec:2cdd-parameter-exploration}

The qualitative parameter dependence of the fold coordinates and the asymptotic slope have been discussed in Section~\ref{sec:2CDD_model}. The initial exploration used $\ta_{\max}=10$, $\Delta\ta=0.05$ and a secondary-branch endpoint typically near $R=100$; this resolution served to identify the general trends, rather than extracting the subleading coefficients. We present below a numerical investigation of the narrow-resonance regime and of vanishing subleading corrections.

\subsubsection{Narrow-resonance limit}
\label{sec:2cdd-narrow-resonance}

\begin{figure}[tb]
    \centering
    \includegraphics[width=0.5\linewidth]{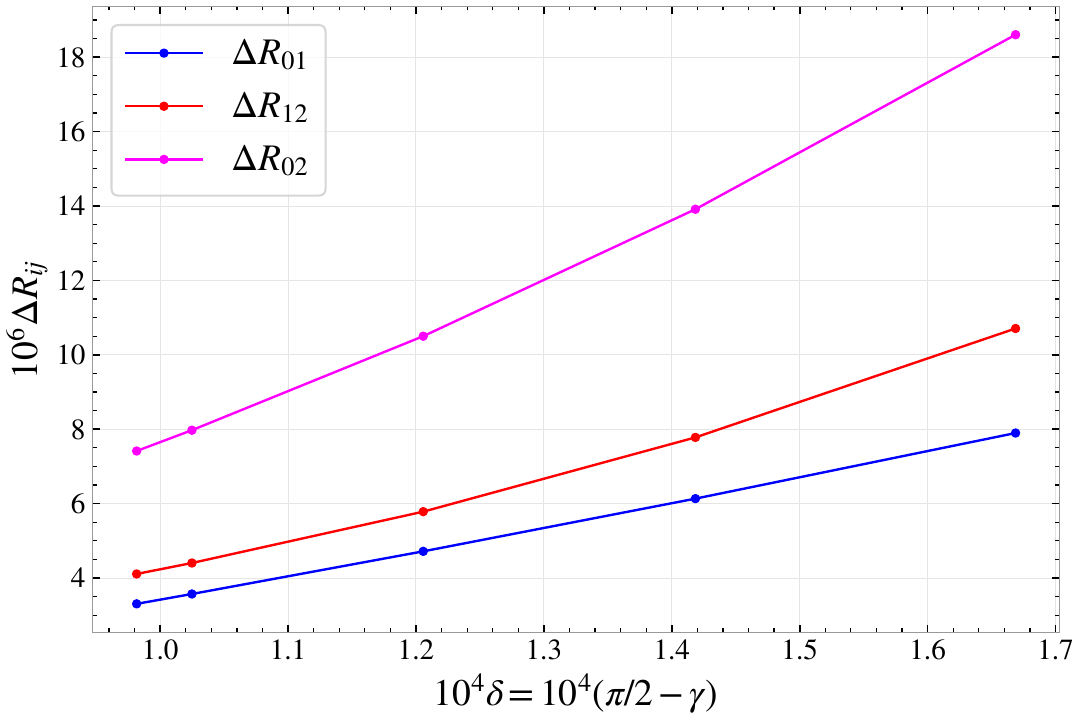}
    \caption{Approach of the three tracked minimum-$R$ folds at $\ta_0=0.5$ approaching the narrow-resonance boundary. The horizontal coordinate is their distance from the boundary, $\delta=\pi/2 -\gamma$; the limit lies to the left. The vertical coordinate is $\Delta R_{ij}=|R_{{\rm c},i}-R_{{\rm c},j}|$, with folds labelled $0,1,2$ as in Fig.~\ref{PALC-narrow-res-lim}. This is based on five consecutive scans at increasing $\gamma$. All three separations decrease over this interval. No extrapolation to $\delta=0$ or scaling exponent is inferred.}
    \label{fig:2cdd-fold-approach}
\end{figure}
We resolved the narrow-resonance region separately from the initial coarse parameter survey. In the even sector, the TBA convolution was evaluated on a uniform rapidity grid using a zero-padded fast Fourier transform (FFT), with the grid refined as the kernel peaks narrowed. Previously identified folds were transported in $\gamma$, and pseudo-arclength continuation followed both sides of each fold. Correcting the resulting states at a common $R$ distinguished different solutions and identified the connections observed within the continuation window. At $\ta_0=1/2$ and $\gamma=1.5706981633974482$, the completed calculation used $|\ta|\leq4$ and $\Delta\ta=1.2270390\times10^{-5}$, approximately eight intervals per width $\cos\gamma$. It resolved three components and six solutions at $R=1.0555251527$. Their discrete TBA residuals were below $1.4\times10^{-14}$; independent adaptive-quadrature checks at the sampled rapidities gave residuals below $2.0\times10^{-13}$. A finer grid reproduced the first two fold positions to within $1.4\times10^{-13}$ in $R$, but the corresponding check of the third fold was not completed. Figure~\ref{fig:2cdd-fold-approach} shows the decreasing separations of the three tracked folds. Small free-energy differences alone do not imply equality of the pseudo-energy profiles: at the common $R$, two solutions on different components differ in ground-state energy by only $6.87\times10^{-5}$, while their maximum pseudo-energy difference is approximately $0.0505$. The calculation establishes the displayed local connections and separations; it neither exhausts all solutions nor excludes connections outside the explored window. At $\ta_0=1/2$, increasing $\gamma$ from $1.5706294490$ to $1.5706981634$ reduces the separation in $R$ between the first and third tracked folds from $1.86\times10^{-5}$ to $7.41\times10^{-6}$. All three pairwise fold separations decrease at each of the five accepted transport steps, as shown in Fig.~\ref{fig:2cdd-fold-approach}. At the final parameter value, used in Fig.~\ref{PALC-narrow-res-lim}, the folds lie near $R=1.05551$, with ground-state energies approximately $-0.41244$, $-0.41343$ and $-0.41414$. The completed scans thus resolve progressively closer folds at finite $R$ and nonzero ground-state energy, without extrapolating to the excluded boundary $\gamma=\pi/2$.

\subsubsection{Vanishing subleading corrections}
\label{subleadingApp}

To resolve the subleading terms, selected parameter scans were repeated with $\ta_{\max}=14$, $\Delta\ta=1/320$ and secondary-branch tails extending to approximately $R=150$, followed by targeted refinements to $\Delta\ta=1/640$ and longer tails. The fitting-window and basis comparisons described above were essential: extending the tail alone does not control discretization errors in the much smaller inverse-power terms. These scans revealed sign changes of $\Gamma_1$, for example between $\gamma=1.45$ and $1.50$ at $\ta_0=0.5$, and motivated tracing the zero locus $\mathcal Z_{\Gamma_1}$ defined in \eqref{Gamma1-zero-locus1}.

To study this structure, we adapted pseudo-arclength continuation to the parameter plane, using an outer continuation with an inner TBA continuation at each trial parameter pair. The inner calculation follows the solution through its Hagedorn fold and extracts $\Gamma_1$ from the secondary-branch tail. The outer calculation corrects a predictor $\boldsymbol p_{\rm pred}=\boldsymbol p_n+\Delta s_{\rm out}\boldsymbol t_n$, where $\boldsymbol p=(\ta_0,\gamma)$ and $\boldsymbol t_n$ is the local unit tangent, by imposing

\beq
\widehat\Gamma_1(\boldsymbol p)=0,
\qquad
\boldsymbol t_n\cdot(\boldsymbol p-\boldsymbol p_{\rm pred})=0.
\label{eq:2cdd-outer-palc}
\eeq

Here $\widehat\Gamma_1$ denotes the numerically fitted coefficient. A fixed fitting prescription defines the outer residual, with two additional windows used as consistency checks. This construction permits continuation through turning points of either coordinate projection, where a scan using $\ta_0$ or $\gamma$ as a single continuation parameter would cease to be suitable.

The final continuation used $\ta_{\max}=14$, $\Delta\ta=1/2560$ and secondary-branch tails extending to $R=240$. The primary fitting window was $50\leq R\leq200$, with $45\leq R\leq180$ and $60\leq R\leq240$ used as controls. The fits retained the linear and constant terms together with the $R^{-3}$, $R^{-5}$ and $R^{-7}$ corrections. Accepted points satisfied $|\widehat\Gamma_1|\leq2\times10^{-7}$ in the primary window and $|\widehat\Gamma_1|\leq10^{-6}$ in both control windows, together with the fit-quality checks. The finely sampled portion used $\Delta s_{\rm out}=0.002$. Agreement between fitting windows controls the sensitivity of the extraction, but does not by itself establish convergence to the continuum zero locus. The continuation shown in Fig.~\ref{fig:2cdd-zero-locus} reached the axis $\ta_0=0$ at $\gamma\simeq0.86145$. At this endpoint, the three fitted values of $\Gamma_1$ were approximately $1.45\times10^{-7}$, $1.38\times10^{-7}$ and $2.97\times10^{-7}$, respectively, while the fitted $\Gamma_2$ remained positive, between $0.0683$ and $0.0693$. The negative-parameter portions are obtained from the exact reflection symmetries of the kernel, rather than from independent continuations. Evaluations on either side of the computed locus determine the local sign of $\Gamma_1$, represented by the coloured bands in Fig.~\ref{fig:2cdd-zero-locus}. Their widths are schematic: these evaluations do not establish a global sign classification throughout the unscanned parameter regions.\\

On $\mathcal Z_{\Gamma_1}$, $\Gamma_2$ controls the leading inverse-power correction whenever it is nonzero, as discussed in Section~\ref{sec:2CDD_model}. Along the computed locus, its fitted value changes sign twice, suggesting candidates for simultaneous cancellation near $(\ta_0,\gamma)\simeq(0.2934,1.4481)$ and $(0.3214,1.0962)$. These locations are interpolations between accepted continuation points, not independently solved simultaneous zeros. The three fitting windows agree on the signs bracketing each candidate, although the second location is more sensitive to the window choice. No further sign changes of the fitted $\Gamma_2$ were detected along the subsequent continuation to $\ta_0=0$. Resolving these cancellations requires finer scans and a dedicated convergence analysis at order $R^{-5}$; these checks were not completed in the present exploration. We therefore identify two candidate simultaneous zeros, without claiming their confirmation or a nonzero $R^{-7}$ leading correction there.

\bibliography{bibliography}
\end{document}